\documentclass[aps,prd,twocolumn,superscriptaddress,nofootinbib,floatfix]{revtex4-2}
\pdfoutput=1
\usepackage{amsmath,amssymb}
\usepackage{tikz}
\usetikzlibrary{arrows.meta,calc}
\definecolor{polecol}{RGB}{196,64,28}
\definecolor{zerocol}{RGB}{24,78,150}
\definecolor{laxcol}{RGB}{246,190,70}
\definecolor{sphcol}{RGB}{222,230,240}
\tikzset{every picture/.style={>={Stealth[length=2mm,width=1.5mm]},line cap=round,line join=round},
 axis/.style={->,black!55,line width=0.5pt},
 lab/.style={font=\small,inner sep=1.5pt},
 slab/.style={font=\footnotesize,inner sep=1.5pt},
 maparrow/.style={<->,black!75,line width=0.8pt},
 pole/.pic={\draw[polecol,line width=1.5pt] (-0.1,-0.1)--(0.1,0.1) (-0.1,0.1)--(0.1,-0.1);},
 zero/.pic={\draw[zerocol,line width=1.2pt,fill=white] (0,0) circle (0.095);},
 lax/.pic={\fill[laxcol,opacity=0.85] (0,0) circle (0.23);},
 sol/.pic={\fill[black] (0,0) circle (0.055);},
 sphere/.pic={\shade[inner color=white,outer color=sphcol] (0,0) circle (1.12);
  \draw[black!35,line width=0.4pt,dashed] (1.12,0) arc (0:180:1.12 and 0.28);
  \draw[black!45,line width=0.4pt] (-1.12,0) arc (180:360:1.12 and 0.28);
  \draw[black!60,line width=0.7pt] (0,0) circle (1.12);}}
\usepackage[colorlinks=true,linkcolor=blue!50!black,citecolor=blue!50!black,urlcolor=blue!50!black]{hyperref}

\newcommand{\tr}{\operatorname{tr}}
\newcommand{\dd}{\mathrm{d}}
\newcommand{\tpsi}{\tilde\psi}
\newcommand{\ve}{\varepsilon}
\newcommand{\cL}{\mathcal L}
\newcommand{\cU}{\mathcal U}
\newcommand{\cC}{\mathcal C}
\newcommand{\Ad}{\mathrm{Ad}}
\newcommand{\CP}{\mathbb{CP}^1}
\newcommand{\sltwo}{\mathfrak{sl}_2(\mathbb C)}

\begin{document}

\title{Nonlocal integrable equations from four-dimensional Chern-Simons theory}

\author{Ilmar Gahramanov}
\affiliation{Department of Physics, Bo\u{g}azi\c{c}i University, 34342 Bebek, Istanbul, T\"urkiye}
\affiliation{Center for Mathematics and its Applications, Khazar University, Mehseti St. 41, AZ1096, Baku, Azerbaijan}
\author{Ali Pazarci}
\affiliation{Department of Physics, Bo\u{g}azi\c{c}i University, 34342 Bebek, Istanbul, T\"urkiye}
\affiliation{Feza G\"ursey Center for Physics and Mathematics, Bo\u{g}azi\c{c}i University, 34684 \c{C}engelk\"oy, Istanbul, T\"urkiye}

\begin{abstract}
We show that the nonlocal reductions of the nonlinear Schr\"odinger (NLS) equation follow from
discrete symmetries of four-dimensional Chern-Simons theory. The singular background ties
reflections of space and time to a transformation of the spectral parameter. For the positive AKNS
flows the order of the pole determines both the Lax pair and the allowed reflections. An
equivariant theory on a double cover of the spectral plane gives the Hirota-Satsuma system and its
exchange reductions. For strings on $\mathbb R_t\times S^3$ the large-spin limit gives the NLS
equation, but the leading action is that of the Landau-Lifshitz model. For multisolitons whose
spectral poles approach a regular point, the rescaled string symplectic form tends to that of the
NLS equation up to a constant factor.
\end{abstract}

\maketitle

\section{Introduction}
\label{sec:intro}

The AKNS system for two independent fields $q$ and $r$
admits, besides the local reduction $r=\nu q^*(x,t)$, the nonlocal reduction
$r(x,t)=\nu q^*(-x,t)$, which was found in~\cite{Ablowitz:2013}. It gives the PT-symmetric nonlocal nonlinear
Schr\"odinger (NLS) equation
\begin{equation}
 iq_t(x,t)=q_{xx}(x,t)-2\nu\,q^2(x,t)\,q^*(-x,t),
 \label{eq:introAM}
\end{equation}
where $\nu=\pm1$. The nonlinear term couples the point $x$ to the mirror point $-x$. The reverse
space-time and reverse time reductions, their matrix and shifted versions, and nonlocal mKdV and
sine-Gordon equations followed~\cite{AM:2017,Ablowitz:2018ayz,Ablowitz:2021kzd}, and nonlocal KdV
equations were obtained from the Hirota-Satsuma system in~\cite{Gurses:2020kve}. In~\cite{Pazarci:2022zha,Pazarci:2026uqh} the authors constructed the
Hamiltonian formalism for the local and nonlocal NLS equations. In all these
works the reduction is imposed on a two-dimensional system. The nonlocal NLS
equation was explained in~\cite{Caudrelier:2018} by a reduction group~\cite{Mikhailov:1981} which also acts on
$x$, and nonlocal reductions were described in~\cite{Gurses:2020dsym} as
discrete symmetry transformations of the unreduced systems. The reductions
of the AKNS hierarchy were collected, separately for the even and the odd flows,
in~\cite{Chen:2018sapm}.

It has recently been shown that the local NLS and KdV equations, together with their Lax
connections and actions, follow from four-dimensional Chern-Simons theory with a singular
boundary condition~\cite{Bittleston:2026tom}. In this framework, introduced by Costello, Witten and
Yamazaki~\cite{Costello:2017dso,Costello:2019tri}, the spectral parameter is a coordinate of
space-time and the Lax connection is the gauge field. The reality conditions used
in~\cite{Bittleston:2026tom} give the local equations.

In this work we show that the nonlocal reductions also have a four-dimensional origin. Each
nonlocal equation is the fixed set of an involution of the four-dimensional data, and the spectral
involution of its Lax pair is the action of this involution on the spectral plane. The equations
themselves are known. The four-dimensional theory gives them a common origin and a criterion.
In the approach of~\cite{Caudrelier:2018}, the reduction group is imposed on the Lax pair of a
given flow. Here the spectral maps $k\mapsto-k^*$ and $k\mapsto-k$ are forced by the symmetry of the
four-dimensional action, and one condition decides which reductions exist for every flow of the
hierarchy. For involutions which reflect $t$, $x$ and the spectral parameter with signs $\rho_t$, $\rho_x$ and
$\alpha$, a reduction of the $n$-th AKNS flow which exchanges $q$ and $r$ exists if and only if
\begin{equation}
 \rho_t\rho_x=\alpha^{n+1} .
 \label{eq:rule}
\end{equation}
Thus the reductions of the even and the odd flows, which were found separately in~\cite{Chen:2018sapm}, follow from the same condition.

The Zakharov-Mikhailov action was derived from four-dimensional Chern-Simons theory
in~\cite{CSV:ZM}, where it was also asked how a Lagrangian multiform could arise in the same way.
In two dimensions multiforms for whole hierarchies were constructed in~\cite{Caudrelier:2022jco}.
Here both the one-form and the singular background depend on $n$, and each choice gives one flow of
the hierarchy. In~\cite{Gahramanov:2026mf} we show that the one-form $\dd z$ can be kept for all the flows if the
background contains all times, and that the four-dimensional action then gives the Lagrangian multiform of the
AKNS hierarchy.

For coupled systems the exchange of the two fields must also be a symmetry of the four-dimensional
theory. For the Hirota-Satsuma system we pass to a double cover of the spectral plane, where this
exchange is a constant symplectic transformation. Among the transformations which preserve the boundary conditions, we also determine which ones are
gauge transformations and which ones carry a surface charge.
For the positive AKNS flows only the constant Cartan rotation can carry a charge, while on the double
cover we find a time-dependent shift of an auxiliary field which leaves the Lax connection
unchanged. These calculations are given in Appendices~\ref{app:gauge} and~\ref{app:HSgauge}.

In~\cite{Gahramanov:2026tln} we obtained the four NLS reductions, the reductions of the third flow and
those of the complex sine-Gordon equation from the discrete symmetries of the string on
$\mathbb R_t\times S^3$. Here we explain why the string reflections also preserve the singular gauge data, and we show how to recover the canonical NLS symplectic form. In the large-spin limit the string gives the NLS equations in a moving frame, while its leading action
describes a Landau-Lifshitz spin. The NLS symplectic form appears in a different limit, in which the
spectral poles of the solitons concentrate at a fixed nonzero point.

The rest of this paper is organized as follows. In Section~\ref{sec:setting} we recall the
construction of~\cite{Bittleston:2026tom}, and in Section~\ref{sec:inv} we classify the involutions which preserve
it. In Section~\ref{sec:flows} we derive the higher and the negative flows and the selection
rule~\eqref{eq:rule}, and in Section~\ref{sec:HS} we treat the Hirota-Satsuma system. In
Sections~\ref{sec:string} and~\ref{sec:regular} we relate the construction to the string sigma
model and study the NLS limit at a regular point of the spectral plane. We conclude with a few remarks and open problems in Section~\ref{sec:concl}. The derivations are given in the appendices.

\section{NLS from four-dimensional Chern-Simons theory}
\label{sec:setting}

We recall the construction of~\cite{Bittleston:2026tom}. The theory lives on $\Sigma\times\CP$, with
coordinates $(t,x)$ on $\Sigma$, the spectral coordinate $z$, and $w=-1/z$ near $z=\infty$. The action is
\begin{equation}
 \begin{gathered}
 S[a]=\frac i{2\pi}\int\omega\wedge\tr\Bigl(a\wedge\dd a+\frac13\,a\wedge[a,a]\Bigr),\\
 \omega=\dd z .
 \end{gathered}
 \label{eq:S}
\end{equation}
In the gauge $a_{\bar z}=0$ the components $a_t$, $a_x$ are holomorphic in $z$ and form a flat
connection on $\Sigma$, i.e., a Lax connection. For NLS the gauge algebra is $\sltwo$, with the basis
$h,e,f$, and $a=a_0+b$ with the singular background
\begin{equation}
 a_0=ih\,(z^2\dd t+z\,\dd x)=\frac{ih}{w^2}\,(\dd t-w\,\dd x) .
 \label{eq:a0}
\end{equation}
The fluctuation $b$ is regular at the double pole $w=0$ of $\omega$ and satisfies, together with the
gauge parameter $\epsilon$, the Lagrangian condition
\begin{equation}
 \begin{gathered}
 b_x=O(w),\quad b_t^h=O(w),\quad w\,b_t^{e,f}+b_x^{e,f}=O(w^2),\\
 \epsilon^h=O(w),\quad \epsilon^{e,f}=O(w^2) .
 \end{gathered}
 \label{eq:bcb}
\end{equation}
The first jet of the frame at $w=0$ gives two complex edge modes $\psi$, $\tpsi$, and the boundary
condition fixes the Lax connection,
\begin{equation}
 \begin{aligned}
 L_x&=ikh+\psi\,e+\tpsi\,f,\\
 L_t&=ik^2h+k\,(\psi\,e+\tpsi\,f)\\
 &\quad+\tfrac i2\bigl(\psi\tpsi\,h+\psi_x\,e-\tpsi_x\,f\bigr),
 \end{aligned}
 \label{eq:LaxNLS}
\end{equation}
with $k=z$. Flatness gives the complexified NLS system
\begin{equation}
 i\psi_t=-\tfrac12\psi_{xx}+\tpsi\,\psi^2,\qquad
 -i\tpsi_t=-\tfrac12\tpsi_{xx}+\tpsi^2\psi ,
 \label{eq:CNLS}
\end{equation}
and the action localizes at $w=0$ to
\begin{equation}
 S_{\rm NLS}=\int\dd t\,\dd x\,\Bigl(-i\tpsi\psi_t+\frac12\psi_x\tpsi_x+\frac12\tpsi^2\psi^2\Bigr) .
 \label{eq:SNLS}
\end{equation}
With $q=-\psi$, $r=-\tpsi$ and $t_{\rm AM}=-t/2$, Eq.~\eqref{eq:CNLS} is the AKNS system
of~\cite{Ablowitz:2018ayz} with independent $q$ and $r$.

\section{Nonlocal reductions as involutions}
\label{sec:inv}

We consider $\iota:a\mapsto\chi(\Phi^*a)$ with
\begin{equation}
 \Phi:(t,x,z)\mapsto(\rho_tt,\rho_xx,\alpha z)\ \ \text{or}\ \ (\rho_tt,\rho_xx,\alpha\bar z),
 \label{eq:ansatz}
\end{equation}
where $\rho_t,\rho_x,\alpha\in\{\pm1\}$, and $\chi$ is a linear automorphism of $\sltwo$ for holomorphic $\Phi$
and an antilinear one for antiholomorphic $\Phi$. The fixed set of an antilinear involution is a
real slice, and that of a linear one is a consistent truncation with complex fields. Let $\chi$ be constant on $\Sigma\times\CP$. Then every involution which preserves the data and acts by an
affine map on $\Sigma$ and by a holomorphic or antiholomorphic automorphism on $\CP$ is conjugate to this
form by translations, real Galilean boosts and
Cartan changes of frame, see Appendix~\ref{app:flows}.

\begin{figure}[t]
\centering
\begin{tikzpicture}
 \begin{scope}
  \fill[sphcol!70] (0,-1.45) rectangle (1.6,1.45);
  \draw[axis] (-1.8,0) -- (2.0,0) node[below=3pt,lab,black] {$x$};
  \draw[axis] (0,-1.5) -- (0,1.8) node[right=3pt,lab,black] {$t$};
  \draw[zerocol,dashed,line width=1.1pt] (0,-1.45) -- (0,1.45);
  \draw[maparrow] (-1.0,0.72) to[bend left=28] (1.0,0.72);
  \pic at (1.1,0.65) {sol}; \pic at (-1.1,0.65) {sol};
  \node[slab,below=2pt] at (1.1,0.62) {$(t,x)$}; \node[slab,below=2pt] at (-1.1,0.62) {$(t,-x)$};
  \node[lab] at (0,-1.85) {space-time $\Sigma$};
 \end{scope}
 \node at (2.17,0.62) {$\times$};
 \begin{scope}[xshift=4.3cm]
  \fill[sphcol!70] (0,-1.45) rectangle (1.6,1.45);
  \draw[axis] (-1.8,0) -- (2.0,0) node[below=3pt,lab,black] {$\mathrm{Re}\,z$};
  \draw[axis] (0,-1.5) -- (0,1.8) node[right=3pt,lab,black] {$\mathrm{Im}\,z$};
  \draw[zerocol,dashed,line width=1.1pt] (0,-1.45) -- (0,1.45);
  \draw[maparrow] (-1.0,0.72) to[bend left=28] (1.0,0.72);
  \pic at (1.1,0.65) {sol}; \pic at (-1.1,0.65) {sol};
  \node[slab,below=2pt] at (1.1,0.62) {$z$}; \node[slab,below=2pt] at (-1.1,0.62) {$-\bar z$};
  \node[lab] at (0,-1.85) {spectral plane};
 \end{scope}
\end{tikzpicture}
\caption{The involution of the PT-symmetric reduction. It reflects $x$ and $\mathrm{Re}\,z$ together and
acts on the gauge algebra by the real structure $\varsigma_\gamma$. The dashed lines are fixed by the
reflections, which exchange the shaded and the unshaded halves. A field in the fixed set is determined at $(t,-x,-\bar z)$ by its value at $(t,x,z)$, so
the two-dimensional equation couples $x$ to $-x$.}
\label{fig:involution}
\end{figure}
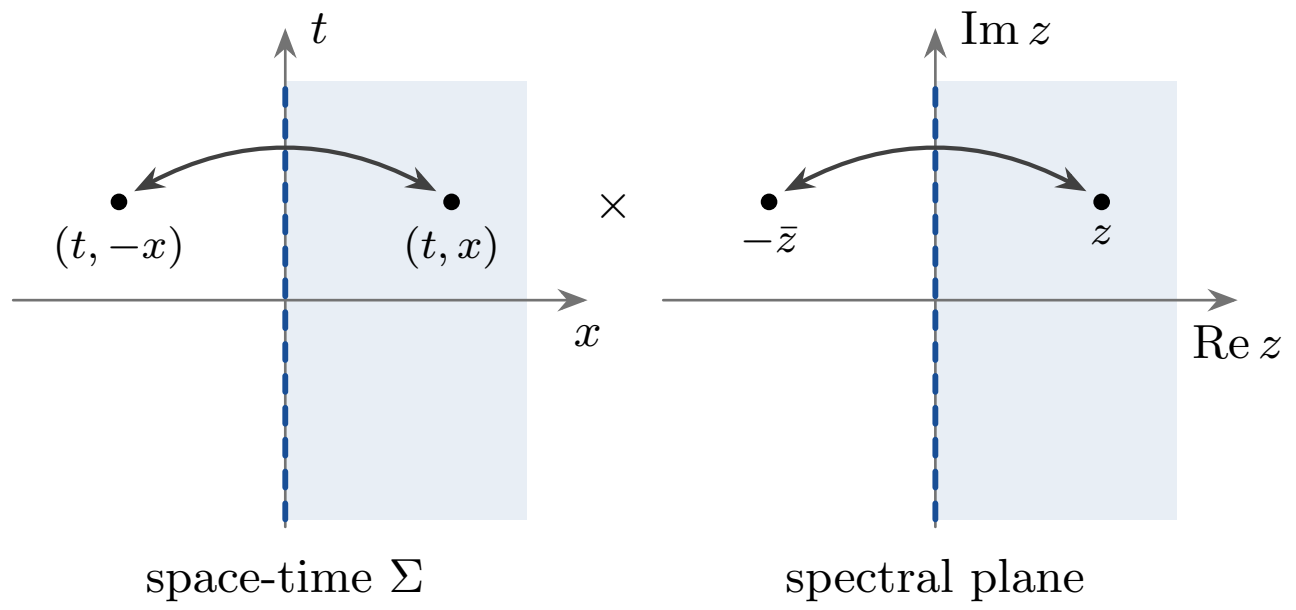

Since $a_0$ takes values in the Cartan line, its invariance requires $\chi(ih)=\eta\,ih$ with $\eta=\pm1$,
and then $a_0$ is invariant if and only if
\begin{equation}
 \eta\,\rho_t=1,\qquad \eta\,\alpha\,\rho_x=1 .
 \label{eq:cond}
\end{equation}
Moreover, $\Phi^*\omega=\alpha\omega$ (or $\alpha\bar\omega$) and $\Phi$ changes the orientation of $\Sigma$ by $\rho_t\rho_x$, so
the action is multiplied by $\rho_t\rho_x\alpha$, which equals one by expression~\eqref{eq:cond}. Hence
\begin{equation}
 S[\iota a]=\begin{cases}
 S[a]&\text{for linear }\iota,\\[2pt]
 S[a]^*&\text{for antilinear }\iota.
 \end{cases}
\end{equation}
In the antilinear case the reversal of the spectral orientation compensates the conjugation of the prefactor $i$ in expression~\eqref{eq:S}, and the action is real on the fixed set. The jets in Eq.~\eqref{eq:bcb} transform as
\begin{equation}
 \begin{aligned}
 b^{(j)}_t&\mapsto\alpha^j\rho_t\,\chi\bigl(b^{(j)}_t\circ\Phi\bigr),\\
 b^{(j)}_x&\mapsto\alpha^j\rho_x\,\chi\bigl(b^{(j)}_x\circ\Phi\bigr),
 \end{aligned}
\end{equation}
and since $\chi$ preserves the Cartan line and either preserves
or exchanges the lines of $e$ and $f$, every vanishing condition is preserved. The mixed condition
on $w\,b_t+b_x$ is preserved because $\alpha\rho_t\rho_x=1$. Hence an involution of the form~\eqref{eq:ansatz} is a symmetry of
the whole construction if and only if it preserves the background. In particular, a reflection of
one coordinate of $\Sigma$ changes the sign of the action, so it must be accompanied by a reflection of
the spectral plane. This is the four-dimensional origin of the spectral maps $k\mapsto-k^*$ and $k\mapsto-k$
in the nonlocal Lax pairs, see Figure~\ref{fig:involution}, and by Eq.~\eqref{eq:cond} time is reversed if and only if $\chi(ih)=-ih$.
Orbifolds of four-dimensional Chern-Simons theory which combine a reflection of the topological
plane with a map of the spectral plane were used for integrable boundaries of lattice
models~\cite{Bittleston:2019gkq,Sheng:2026kih}. Here the involutions act on the theory with the
singular boundary condition, and their fixed sets are field theories on all of $\Sigma$.

The automorphisms with $\eta=+1$ are the Cartan conjugations $\Ad_d$, $d=\mathrm{diag}(c,c^{-1})$ (with $c^4=1$ for an involution), and the
real structures
\begin{equation}
 \varsigma_\gamma(S)=-\gamma^{-1}S^\dagger\gamma ,
\end{equation}
with $\gamma=\mathbf 1$ for $\mathfrak{su}(2)$ and $\gamma=\mathrm{diag}(1,-1)$ for $\mathfrak{su}(1,1)$. Those with
$\eta=-1$ are the complex conjugation $\mathcal K(S)=S^*$ of the matrix entries and the maps $\phi_\lambda$, $\lambda\in\mathbb C^*$, defined on the Chevalley basis by
\begin{equation}
 \phi_\lambda(h)=-h,\quad
 \phi_\lambda(e)=-\lambda f,\quad
 \phi_\lambda(f)=-\lambda^{-1}e .
\end{equation}
Thus $\phi_1(S)=-S^T$. The transformation of the fields also includes the pullback of $\dd x$. The constant term
$Q=\psi\,e+\tpsi\,f$ of $L_x$ is mapped to $\rho_x\chi(Q\circ\Phi)$. For the linear exchange one has $\rho_t=-1$ and
$\rho_x=-\alpha$, so that $(\psi,\tpsi)$ is mapped to $\alpha(\lambda^{-1}\tpsi,\lambda\psi)$ at the reflected point.
The maps $\varsigma_\gamma$ and $\phi_\lambda$ exchange $\psi$ and $\tpsi$ and give reductions, while $\Ad_d$ and $\mathcal K$ give
symmetries. The resulting eight types are listed in Table~\ref{tab:eight}. Spectral inversions are
excluded, since they move the pole of $\omega$. The four reductions are
\begin{equation}
 \begin{gathered}
 r=\nu\,q^*(x,t),\qquad r=\nu\,q^*(-x,t),\\
 r=\nu\,q(-x,-t),\qquad r=\nu\,q(x,-t),
 \end{gathered}
 \label{eq:four}
\end{equation}
which are precisely the local, PT-symmetric, reverse space-time and reverse time equations
of~\cite{Ablowitz:2013,AM:2017}.

\begin{table*}[t]
\centering
\footnotesize
\setlength{\tabcolsep}{4pt}
\renewcommand{\arraystretch}{1.15}
\newcommand{\cell}[3]{\begin{tabular}[t]{@{}c@{}}#1\\ $#2$\\[1pt] {\footnotesize$#3$}\end{tabular}}
\begin{tabular}{@{}l|cc|cc@{}}
 & $\rho_t=+1,\ \rho_x=+1$ & $\rho_t=+1,\ \rho_x=-1$ & $\rho_t=-1,\ \rho_x=-1$ & $\rho_t=-1,\ \rho_x=+1$\\
 & \multicolumn{2}{c|}{$\eta=+1$} & \multicolumn{2}{c}{$\eta=-1$}\\
\hline
\rule{0pt}{3.2ex}antilinear
 & \cell{\textbf{local}}{r=\nu q^*(x,t)}{\varsigma_\gamma,\ z\mapsto\bar z}
 & \cell{\textbf{PT-symmetric}}{r=\nu q^*(-x,t)}{\varsigma_\gamma,\ z\mapsto-\bar z}
 & \cell{PT symmetry}{q\mapsto -q^*(-x,-t)}{\mathcal K,\ z\mapsto\bar z}
 & \cell{time reversal}{q\mapsto q^*(x,-t)}{\mathcal K,\ z\mapsto-\bar z}\\[1.2ex]
\hline
\rule{0pt}{3.2ex}linear
 & \cell{Cartan symmetry}{(q,r)\mapsto(c^2q,c^{-2}r)}{\Ad_d,\ z\mapsto z}
 & \cell{parity}{q\mapsto -c^2q(-x,t)}{\Ad_d,\ z\mapsto-z}
 & \cell{\textbf{reverse space-time}}{r=\nu q(-x,-t)}{\phi_\lambda,\ z\mapsto z}
 & \cell{\textbf{reverse time}}{r=\nu q(x,-t)}{\phi_\lambda,\ z\mapsto-z}\\[1.2ex]
\end{tabular}
\caption{The eight symmetry types of the four-dimensional data which preserve the NLS background,
in the variables of~\cite{Ablowitz:2018ayz}. Each entry gives the name, the action on the fields (with $c^4=1$ for involutions), and
the automorphism $\chi$ together with the action on the spectral parameter. The four reductions, in
boldface, exchange $\psi$ and $\tpsi$ and give the local and nonlocal NLS equations. The other four
types are symmetries.}
\label{tab:eight}
\end{table*}

Representatives of the eight types are generated by the real structure $\cC$, i.e., $z\mapsto\bar z$ with
$\chi=\varsigma_\gamma$, and two linear involutions,
\begin{equation}
 \begin{aligned}
 R&:(t,x,z)\mapsto(t,-x,-z),\quad \chi=\mathrm{id},\\
 \Theta&:(t,x,z)\mapsto(-t,x,-z),\quad \chi=\phi_1 .
 \end{aligned}
 \label{eq:group}
\end{equation}
The local equation corresponds to $\cC$, the PT-symmetric one to $\cC R$, the reverse space-time one to
$R\Theta$, and the reverse time one to $\Theta$.\footnote{The involution $R$ alone does not give a new equation, since $\chi=\mathrm{id}$ does not exchange
$e$ and $f$. It acts as $q(x,t)\mapsto-q(-x,t)$ and $r(x,t)\mapsto-r(-x,t)$, and gives no relation between
$q$ and $r$. Its fixed set consists of the odd solutions of the AKNS system, where $q$ and $r$ are still
independent. Composing $R$ with a Cartan conjugation with $c^2=-1$ gives the even solutions. Both are
cases of the parity symmetry in Table~\ref{tab:eight}. The involutions $\cC\Theta$ and $\cC R\Theta$ also do not
exchange $q$ and $r$, and they give the two symmetries with $\eta=-1$.} Conjugation by translations gives the shifted reductions
of~\cite{Ablowitz:2021kzd}. The constant $\nu$ is determined by the automorphism. For the linear reductions it is
the product $\alpha\lambda$, where $\lambda$ is the parameter of $\phi_\lambda$, and all its values are equivalent under the
Cartan scaling. For the antilinear reductions it is the sign fixed by the real form. In the PT-symmetric case
the compact form $\mathfrak{su}(2)$ gives $\nu=+1$, opposite to the local case. The extra sign is the
factor $\alpha=-1$, which comes from $w\mapsto-w$. Replacing $h$ by a grading element of
$\mathfrak{sl}_{N+M}(\mathbb C)$ gives the matrix NLS equations of Fordy-Kulish
type~\cite{Fordy:1983ax}, and the transposes in the matrix reductions of~\cite{Ablowitz:2018ayz} are
the outer automorphism $S\mapsto-S^T$.

\section{Higher and negative AKNS flows}
\label{sec:flows}

\begin{figure*}[t]
\centering
\begin{tikzpicture}
 \begin{scope}[xshift=0cm]
  \pic at (0,0) {sphere};
  \pic at (0,1.12) {lax}; \pic at (0,1.12) {pole};
  
  \node[slab] at (0,1.55) {$\infty$, order $2$};
  \node[slab] at (0,-1.55) {\phantom{$0$}};
  \node[lab,align=center,anchor=north] at (0,-1.95) {(a) NLS\\[2pt] $\omega=\dd z$};
 \end{scope}
 \begin{scope}[xshift=3.45cm]
  \pic at (0,0) {sphere};
  \pic at (0,1.12) {lax}; \pic at (0,1.12) {pole}; \pic at (0,-1.12) {zero};
  
  \node[slab] at (0,1.55) {$\infty$, order $n$};
  \node[slab] at (0,-1.55) {$0$, order $n-2$};
  \node[lab,align=center,anchor=north] at (0,-1.95) {(b) $n$-th flow\\[2pt] $\omega=z^{n-2}\dd z$};
 \end{scope}
 \begin{scope}[xshift=6.9cm]
  \pic at (0,0) {sphere};
  \pic at (0,1.12) {lax}; \pic at (0,1.12) {pole}; \pic at (0,-1.12) {lax}; \pic at (0,-1.12) {pole};
  \draw[maparrow] (0.22,0.8) to[bend left=38] (0.22,-0.8); \node[slab] at (-0.22,-0.02) {$z\mapsto\mu/z$};
  \node[slab] at (0,1.55) {$\infty$, order $1$};
  \node[slab] at (0,-1.55) {$0$, order $1$};
  \node[lab,align=center,anchor=north] at (0,-1.95) {(c) negative flow\\[2pt] $\omega=\dd z/z$};
 \end{scope}
 \begin{scope}[xshift=10.35cm]
  \pic at (0,0) {sphere};
  \pic at (0,1.12) {lax}; \pic at (0,1.12) {pole}; \pic at (0,-1.12) {zero};
  \draw[maparrow] (-0.62,0.52) to[bend left=40] (0.62,0.52); \node[slab] at (0,0.0) {$z\mapsto-z$};
  \node[slab] at (0,1.55) {$\infty$, order $3$};
  \node[slab] at (0,-1.55) {$0$, order $1$};
  \node[lab,align=center,anchor=north] at (0,-1.95) {(d) Hirota-Satsuma\\[2pt] $\omega=z\,\dd z$};
 \end{scope}
 \begin{scope}[xshift=13.8cm]
  \pic at (0,0) {sphere};
  \pic at (0,1.12) {pole}; \pic at (0,-1.12) {pole}; \pic at (-0.78,-0.2) {lax}; \pic at (0.78,-0.2) {lax}; \pic at (-0.78,-0.2) {zero}; \pic at (0.78,-0.2) {zero};
  \node[slab] at (-0.5,-0.66) {$-\ve^{-1}$}; \node[slab] at (0.55,-0.66) {$\ve^{-1}$};
  \node[slab] at (0,1.55) {$\infty$, order $2$};
  \node[slab] at (0,-1.55) {$0$, order $2$};
  \node[lab,align=center,anchor=north] at (0,-1.95) {(e) string\\[2pt] $\omega=(\ve-\ve^{-1}k^{-2})\,\dd k$};
 \end{scope}
 \begin{scope}[yshift=-3.3cm]
  \pic at (2.6,0) {pole}; \node[lab,right] at (2.8,0) {pole of $\omega$};
  \pic at (6.1,0) {zero}; \node[lab,right] at (6.3,0) {zero of $\omega$};
  \pic at (9.5,0) {lax}; \node[lab,right] at (9.8,0) {pole of the Lax connection};
 \end{scope}
\end{tikzpicture}
\caption{The one-forms $\omega$ on the spectral sphere. The labels give the orders of its poles
and zeros. In (a) to (d) the poles of the Lax connection lie at poles of $\omega$, where the background is singular. In (e) they lie at the zeros
of $\omega$. The arrows show the exchange of the poles in (c) and the covering involution in (d).}
\label{fig:oneforms}
\end{figure*}
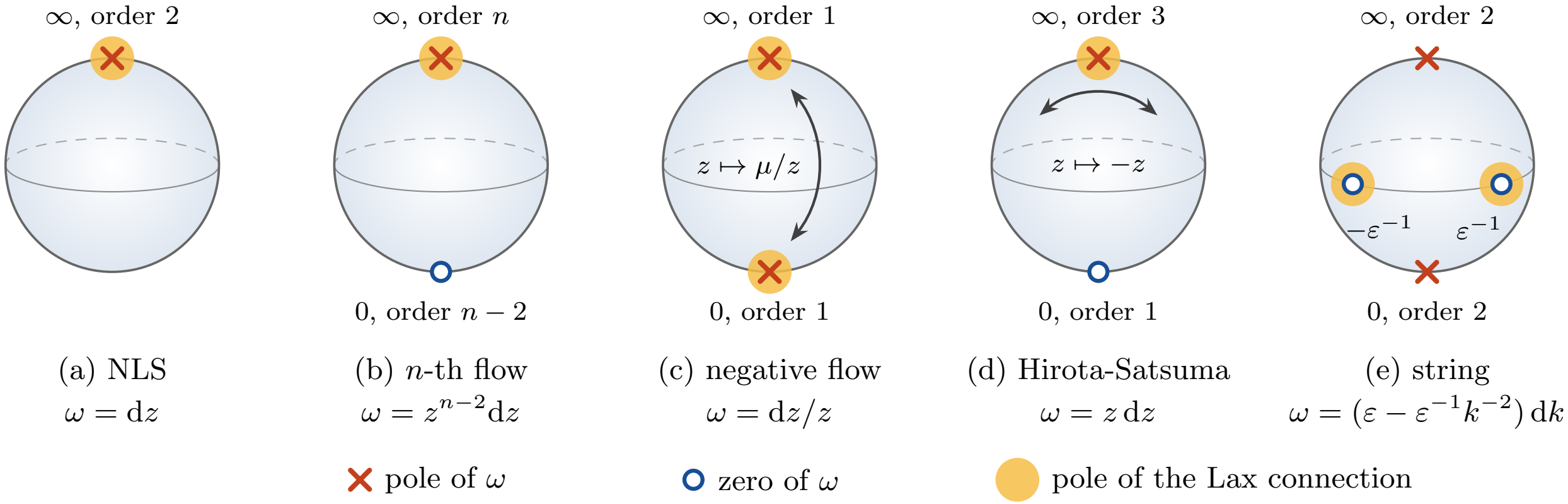

The other flows of the AKNS hierarchy follow from a change of the pole structure of $\omega$. The one-forms
used in this paper are compared in Figure~\ref{fig:oneforms}. We take
\begin{equation}
 \begin{gathered}
 \omega=z^{n-2}\dd z,\qquad a_0=ih\,(z^n\dd t+z\,\dd x),\\
 b^{(0)}_t=0,\qquad b^{(j)}_x=0,\quad j=0,\dots,n-2 ,
 \end{gathered}
 \label{eq:bcn}
\end{equation}
where $b^{(j)}$ is the coefficient of $w^j$ in the fluctuation at the pole of order $n$. This is a Lagrangian condition, and the corresponding action is given in Appendix~\ref{app:flows}. For
$n=2$ it gives the same Lax pair as the mixed condition~\eqref{eq:bcb}, but we do not claim that the
two are equivalent off shell. For $n>2$ the one-form has a zero at $z=0$, and we consider connections which are
regular there. In Appendix~\ref{app:flows} we show that for every $n\geq2$ one obtains the Lax connection
\begin{equation}
 L_x=(k\,\cU)_+,\qquad L_t=(k^n\cU)_+ ,
 \label{eq:Lflow}
\end{equation}
where $\cU$ is the resolvent of the AKNS hierarchy built from the edge modes. The zero curvature
condition is the $n$-th AKNS flow for two independent fields. For $n=3$ it is the complex mKdV
system. Boundary conditions at poles of higher order were studied
in~\cite{Benini:2020skc}, and Lagrangian multiforms for the AKNS hierarchy were constructed
in~\cite{Caudrelier:2020bwq,Caudrelier:2022jco}. In our construction the polynomial AKNS connection is singled out by the jets at infinity together
with the regularity at the zero of $\omega$, which excludes additional poles.

The invariance conditions of the background become
\begin{equation}
 \eta\,\alpha^n\rho_t=1,\qquad \eta\,\alpha\,\rho_x=1 ,
\end{equation}
which give the selection rule~\eqref{eq:rule}. The reason is that $\omega$ is odd under $z\mapsto-z$ for
even $n$ and even for odd $n$. Thus the even flows have the four
reductions~\eqref{eq:four}, while the odd flows have only reductions with $\rho_t=\rho_x$, i.e., the local ones and those which
reflect both $x$ and $t$, each with a linear or an antilinear exchange, in agreement
with~\cite{Chen:2018sapm}. For $n=3$ this gives
$4q_t=-q_{xxx}+6qrq_x$. With $T=t/4$ the reverse space-time reduction gives the nonlocal mKdV equation of~\cite{AM:2017},
\begin{equation}
 q_T+q_{xxx}-6\nu\,q\,q(-x,-T)\,q_x=0 ,
\end{equation}
and its complex version.

\paragraph{Negative flow and sine-Gordon equations.} The first negative flow has a pole at the origin of the spectral plane. The complex sine-Gordon equation is known as a negative AKNS symmetry flow~\cite{Aratyn:2000wr,Vekslerchik:2012}, closely related to the wave-map construction of~\cite{Terng:Wave}. The sine-Gordon and complex sine-Gordon equations were obtained in~\cite{Fukushima:2021ako} from a four-dimensional theory with two order defects at simple poles. Here we prescribe the singular Cartan parts at both poles and study how the exchange of the poles
acts on the fields. We compare only the equations with those of that paper, and
not the actions. We take
\begin{equation}
 \omega=\frac{\dd z}z,\qquad a_0=ih\Bigl(z\,\dd x+\frac\mu z\,\dd t\Bigr),
\end{equation}
where $\mu$ is real and nonzero. At a simple pole the boundary term pairs $b_t^{(0)}$ with $b_x^{(0)}$, so a Lagrangian condition sets one of them to zero. We choose
\begin{equation}
 b_t=0\ \text{at}\ z=\infty,\qquad b_x=0\ \text{at}\ z=0 ,
 \label{eq:bcneg}
\end{equation}
i.e., at each pole the component along which the background is regular vanishes, as for the chiral
order defects of~\cite{Costello:2019tri}. In a frame normalized at infinity $L_t$ vanishes there, while at
zero $L_x$ is regular. The prescribed principal parts thus give
\begin{equation}
 L_x=ihz+Q,\qquad L_t=\frac Az,\qquad A=\mu\,g_0\,ih\,g_0^{-1},
 \label{eq:Lneg}
\end{equation}
where $Q$ and $g_0$ do not depend on $z$. The frame is $1+g_1/z+\cdots$ near $z=\infty$ and
$g_0(1+zf_1+\cdots)$ near $z=0$. Comparing the constant terms we find
\begin{equation}
 \begin{gathered}
 Q=[g_1,ih]+b_x|_{\infty}=-(\partial_xg_0)\,g_0^{-1},\\
 g_0^{-1}\partial_tg_0=\mu\,[f_1,ih]+b_t|_{0}.
 \end{gathered}
 \label{eq:negcurrents}
\end{equation}
The Cartan parts of these two currents come only from $b_x|_\infty$ and $b_t|_0$. Flatness makes the
first one independent of $t$ and the second one independent of $x$. We restrict to the sector in
which both chiral functions vanish, so that $Q=qe+rf$. The reflections and the exchange of the poles
considered below preserve the conditions~\eqref{eq:bcneg} and this sector. The remaining gauge
freedom is discussed in Appendix~\ref{app:gauge}.
Here $q$ and $r$ denote the entries of $Q$ itself, without the signs of Section~\ref{sec:setting}. With
$s=-2iA_{11}$ flatness gives
\begin{equation}
 \begin{gathered}
 A=\frac i2\begin{pmatrix}s&-q_t\\r_t&-s\end{pmatrix},\\
 q_{xt}+2sq=r_{xt}+2sr=s_x+(qr)_t=0 ,
 \end{gathered}
\end{equation}
the negative AKNS equations of~\cite{AM:2017}, and the orbit of $A$ fixes $s^2-q_tr_t=4\mu^2$. The
inverse scattering method for a negative first-order coupled Klein-Gordon system was developed
in~\cite{Sabaz:2026vdg}. In the rotation sector $g_0=\exp(\frac u2(e-f))$ one has
\begin{equation}
 q=-r=-\tfrac12u_x,\ \ s=2\mu\cos u,\ \ u_{xt}=-4\mu\sin u,
\end{equation}
where the last relation, the sine-Gordon equation, is the frame equation. Here $\rho_t\rho_x=1$, as for
odd $n$, and the linear exchange gives the reverse space-time nonlocal sine-Gordon equation. On the
frame, this relation is a parity condition. With
\begin{equation}
 g_0=e^{\beta_1h}R(\theta)\,e^{\beta_2h},
\end{equation}
where $R(\theta)$ is a rotation, the fixed set consists of even $\theta$ and odd $\beta_{1,2}$, up to constants. The
nonlocality appears only when $g_0$ is eliminated in favor of $q$ and $s$. For example, for
$\mu=-1/4$ the kink $u=4\arctan e^{x+t}$ gives the solution $q=-\operatorname{sech}(x+t)$ of
the real nonlocal sine-Gordon equation.

The negative flow also has involutions which exchange its two poles. The map
\begin{equation}
 \Phi_P:\ (x,t,z)\mapsto\Bigl(t,\,x,\,\frac\mu z\Bigr),\qquad \chi=\mathrm{id},
\end{equation}
satisfies $\Phi_P^*\omega=-\omega$, changes the orientation of $\Sigma$ and preserves the background. Since
it exchanges the frames at the two poles, it acts on $g_0$ as
$g_0(x,t)\mapsto g_0(t,x)^{-1}$. In the parametrization $g_0=e^{i\beta_1\sigma_3}e^{i\theta\sigma_1}e^{i\beta_2\sigma_3}$ the fields
\begin{equation}
 p=\sin\theta\,e^{i(\beta_1-\beta_2)},\qquad \tilde p=\sin\theta\,e^{-i(\beta_1-\beta_2)}
\end{equation}
satisfy the complex sine-Gordon system
\begin{equation}
 \partial_x\partial_tp+\frac{\tilde p\,\partial_xp\,\partial_tp}{1-p\tilde p}+4\mu\,p(1-p\tilde p)=0 ,
\end{equation}
together with the same equation with $p$ and $\tilde p$ exchanged. The inversion of $g_0$ alone changes the signs of both off-diagonal entries. To exchange them, we take $s_0=\pm1$, $B=\left(\begin{smallmatrix}0&1\\-\nu&0\end{smallmatrix}\right)$ and use
\begin{equation}
 (x,t,z)\mapsto(s_0t,s_0x,-s_0\mu/z),\qquad
 \chi=\Ad_B .
\end{equation}
Since $BhB^{-1}=-h$, this map preserves the background, and it acts on the frame as
$g_0\mapsto B\,g_0(s_0t,s_0x)^{-1}B^{-1}$, whose lower left entry is $i\nu p(s_0t,s_0x)$. For the antilinear map we
use $z\mapsto s_0\mu/\bar z$ and $\chi=\Ad_{B'}\mathcal K$, where $B'$ is obtained from $B$ by replacing $\nu$ with $-\nu$. The
extra sign compensates the conjugation of $i$ in the off-diagonal entries. The fixed sets of these
maps are
\begin{equation}
 \begin{gathered}
 \tilde p(x,t)=\nu\,p(\pm t,\pm x),\\
 \tilde p(x,t)=\nu\,p^*(\pm t,\pm x),
 \end{gathered}
 \label{eq:CSGred}
\end{equation}
with equal signs, where $\nu\in\mathbb C^*$ in the linear and $\nu\in\mathbb R^*$ in the antilinear cases. These are
the four reductions of the complex sine-Gordon system in~\cite{Gahramanov:2026tln} which exchange the
light-cone coordinates.

\section{The Hirota-Satsuma system on a double cover}
\label{sec:HS}

For the KdV construction of~\cite{Bittleston:2026tom} the singular background is
\begin{equation}
 a_0=-(zf+e)(z\,\dd t+\dd x) .
\end{equation}
The same analysis forces $\rho_t=\rho_x$ and $\alpha=1$, and no new equation appears. This is the four-dimensional form of the remark
in~\cite{Gurses:2020kve} that a nonlocal KdV equation cannot be obtained from a one-component
system. The starting point there is instead the Hirota-Satsuma (HS) system for $u$ and $v$,
whose scattering problem was studied in~\cite{Dodd:HS}. With the time normalization of~\cite{Satsuma:1982pc} its scalar Lax equation is
\begin{equation}
 L_t=\bigl[(L^{3/4})_+,L\bigr],\qquad L=(\partial^2+u)(\partial^2+v) .
\end{equation}
On the double cover introduced below, the exchange $u\leftrightarrow v$ is a symplectic permutation of two blocks. The first-order system belongs to the twisted current algebra
\begin{equation}
 \begin{gathered}
 \mathfrak{sp}_4[z]^{\mathbb Z_2}:\quad X(z)\mapsto\mathcal S\,X(-z)\,\mathcal S,\\
 \mathcal S=\mathrm{diag}(1,1,-1,-1),
 \end{gathered}
\end{equation}
where $z^2$ is the eigenvalue of $L$. On this double cover the HS connection is the KdV connection
at $+z$ on one sheet and at $-z$ on the other, coupled by $u-v$. We therefore take the
gauge algebra $\mathfrak{sp}_4$, fields equivariant under $(z,a)\mapsto(-z,\mathcal Sa\mathcal S)$, in the spirit of
the dihedral affine Gaudin models of~\cite{Vicedo:2017cge}, and $\omega=z\,\dd z$, with a zero at the
branch point and a triple pole at $z=\infty$. With regularity at $z=0$ and the Lagrangian condition
$b^{(0)}_t=b^{(0)}_x=b^{(1)}_x=0$ at the triple pole, the procedure of Section~\ref{sec:setting} gives a Lax connection
whose scalar operator is $(\partial^2+u)(\partial^2+v)$ (Appendix~\ref{app:sp4}), and flatness gives the HS system
\begin{equation}
 \begin{aligned}
 a\,u_t&=-u_{xxx}+3v_{xxx}-6uu_x+6vu_x+12v_xu,\\
 a\,v_t&=-v_{xxx}+3u_{xxx}-6vv_x+6uv_x+12u_xv,
 \end{aligned}
 \label{eq:HS}
\end{equation}
where $a=8/\beta$ for the background $-\Lambda\,\dd x-\beta\Lambda^3\dd t$ of Appendix~\ref{app:sp4}.\footnote{At the branch point $z=0$ the connection $L_x$ of Appendix~\ref{app:sp4} is block diagonal, and its
two blocks are equivalent to the operators $\partial^2+v$ and $\partial^2+u$. Let $F_1$ and $F_2$ be the ratios
of two solutions for these operators. Then $v=\frac12\{F_1,x\}$ and $u=\frac12\{F_2,x\}$, where $\{F,x\}$ is
the Schwarzian derivative, and with a suitable choice of the solutions Eq.~\eqref{eq:HS} becomes
$a\,\partial_tF_1=(3\{F_2,x\}-\{F_1,x\})\,\partial_xF_1$ and the same equation with $F_1$ and $F_2$ exchanged. In
terms of $u$ and $v$ the system is Hamiltonian with respect to the direct sum of two classical Virasoro
brackets, with the density $6uv-u^2-v^2$. In other variables this is the Poisson structure
of~\cite{Popowicz:1997qp}. For the Virasoro bracket of the KdV equation see the review~\cite{Prochazka:2024xyd}. We do
not derive this bracket from the four-dimensional action.}

Every term on the right-hand side has an odd number of $x$-derivatives. Hence the exchange
reductions require
\begin{equation}
 \begin{aligned}
 v(x,t)&=u(\rho_xx,\rho_tt): &\quad \rho_t\rho_x&=1,\\
 v(x,t)&=u^*(\rho_xx,\rho_tt): &\quad a^*&=\rho_t\rho_x\,a .
 \end{aligned}
\end{equation}
A reflection of one coordinate thus needs an imaginary $a$, which explains the two time
normalizations among the six cases of~\cite{Gurses:2020kve}. Each case is the fixed set of a
symmetry of the four-dimensional theory. This symmetry is the reflection of $\Sigma$ composed with the
conjugation by $PD_{\rho_x}$, where $P$ exchanges the two blocks, $D_+=\mathbf 1$ and
$D_-=\mathrm{diag}(i,-i,i,-i)$, and in the antilinear case also with the complex conjugation and
$z\mapsto\bar z$.

The antilinear reflection of one coordinate requires a different phase of the one-form. In the NLS theory the
action transforms with the factor $\rho_t\rho_x\alpha=1$, where $\alpha$ comes from $\omega=\dd z$. The one-form
$z\,\dd z$ is even under $z\mapsto-z$, so this factor is absent, and the action transforms with $\rho_t\rho_x$,
which equals $-1$ for the reflection of one coordinate. We therefore use $\omega=iz\,\dd z$, which an
antiholomorphic map sends to $-\bar\omega$, and this supplies the missing sign. The constant phase changes
neither the flatness nor the boundary condition, and it multiplies the localized action by a
constant.

\section{NLS from strings on \texorpdfstring{$\mathbb R_t\times S^3$}{R x S3}}
\label{sec:string}

We collect the coordinates of $S^3$ into $g\in SU(2)$, or $g\in SL_2(\mathbb C)$ for the complexified string.
In conformal gauge with $X^0=\tau$ the equations of motion and the Virasoro constraints are
\begin{equation}
 \begin{gathered}
 \partial_+J_-+\partial_-J_+=0,\qquad \tr J_\pm^2=-2,\\
 J_\pm=\partial_\pm g\,g^{-1},
 \end{gathered}
\end{equation}
and the Lax connection is~\cite{Zakharov:1973pp}
\begin{equation}
 \cL_\pm=-\frac{J_\pm}{1\pm y},\qquad \Psi(0)=g,\qquad \Psi(\infty)=\mathbf 1 .
 \label{eq:Laxstring}
\end{equation}
The principal chiral model is the theory~\eqref{eq:S} with~\cite{Costello:2019tri,Delduc:2019whp}
\begin{equation}
 \omega=\frac{1-y^2}{y^2}\,\dd y ,
 \label{eq:omegaPCM}
\end{equation}
and the string adds the Virasoro constraints. The BMN string $g=e^{i\tau\sigma_3}$~\cite{Berenstein:2002jq}
has the connection
\begin{equation}
 \cL_0=-ih\,\dd Z,\qquad Z=\frac{\tau-y\,\sigma}{1-y^2} .
\end{equation}
For an involution as in Eq.~\eqref{eq:ansatz}, with $(\tau,\sigma,y)$ in place of $(t,x,z)$, this background is
invariant if and only if the conditions~\eqref{eq:cond} hold. The one-form~\eqref{eq:omegaPCM} is odd
under $y\mapsto-y$, as $\dd z$ is under $z\mapsto-z$. Therefore the discrete symmetries of the string, parity $P$, time reversal $T$ and
conjugation $K$, are the involutions $R$, $\Theta$ and $\cC$ of Eq.~\eqref{eq:group}, after a constant
conjugation by $\sigma_2$ for $T$ and $K$. On the string side, the conditions~\eqref{eq:cond} are the rule
of~\cite{Gahramanov:2026tln} that the fixed sets involve the Hermitian conjugation if $\tau$ is
preserved and the transposition if it is reversed. The transposition $g\mapsto g^T$ is the map
$y\mapsto1/y$ with $\chi=\phi_1$, which exchanges the two double poles and has no counterpart in the NLS
theory.

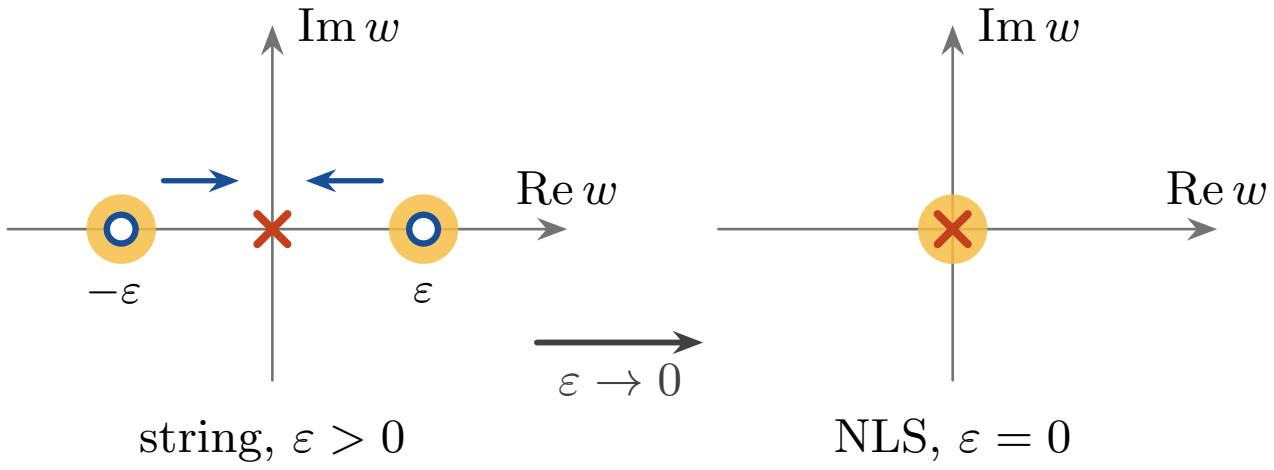
\begin{figure}[t]
\centering
\begin{tikzpicture}
 \begin{scope}
  \draw[axis] (-1.75,0) -- (1.95,0) node[above=3pt,lab,black] {$\mathrm{Re}\,w$};
  \draw[axis] (0,-1.0) -- (0,1.35) node[right=3pt,lab,black] {$\mathrm{Im}\,w$};
  \pic at (-1.0,0) {lax}; \pic at (1.0,0) {lax}; \pic at (-1.0,0) {zero}; \pic at (1.0,0) {zero}; \pic at (0,0) {pole};
  \node[slab] at (-1.05,-0.42) {$-\ve$}; \node[slab] at (1.0,-0.42) {$\ve$};
  \draw[->,zerocol,line width=1pt] (-0.72,0.32) -- (-0.22,0.32); \draw[->,zerocol,line width=1pt] (0.72,0.32) -- (0.22,0.32);
  \node[lab] at (0,-1.4) {string, $\ve>0$};
 \end{scope}
 \draw[->,black!75,line width=1.1pt] (1.75,-0.75) -- (2.85,-0.75) node[midway,below=2pt,lab] {$\ve\to0$};
 \begin{scope}[xshift=4.5cm]
  \draw[axis] (-1.55,0) -- (1.75,0) node[above=3pt,lab,black] {$\mathrm{Re}\,w$};
  \draw[axis] (0,-1.0) -- (0,1.35) node[right=3pt,lab,black] {$\mathrm{Im}\,w$};
  \pic at (0,0) {lax}; \pic at (0,0) {pole};
  \node[lab] at (0,-1.4) {NLS, $\ve=0$};
 \end{scope}
\end{tikzpicture}
\caption{The spectral plane near the double pole $w=0$ of $\omega$, with the symbols of
Figure~\ref{fig:oneforms}. The zeros of $\omega$ are the poles $w=\mp\ve$ of the string Lax connection. In the large-spin limit they merge with the
double pole, and the connection acquires the singular background~\eqref{eq:a0}.}
\label{fig:confluence}
\end{figure}

We remove the BMN phase and use the variables of the large-spin limit~\cite{Kruczenski:2004kw},
\begin{equation}
 \begin{gathered}
 g=\tilde g\,e^{i\tau\sigma_3},\qquad K=\tilde g^{-1}\dd\tilde g,\\
 \sigma=\frac x\ve,\qquad \tau=\frac t{\ve^2},\qquad k=-\frac1{\ve y} .
 \end{gathered}
 \label{eq:coords}
\end{equation}
Since $\tilde g^{-1}J_\pm\tilde g=ih+K_\pm$ with $K_\pm=\ve^2K_t\pm\ve K_x$, the gauge transformation by $\tilde g$
gives,
exactly in $\ve$,
\begin{equation}
 \begin{aligned}
 L_x&=\frac{ikh+K_x+\ve^2k\,K_t}{1-\ve^2k^2},\\
 L_t&=\frac{ik^2h+k\,K_x+K_t}{1-\ve^2k^2} .
 \end{aligned}
 \label{eq:exactk}
\end{equation}
We assume a smooth expansion in $\ve$. At leading order the difference of the Virasoro constraints sets
the Cartan component of $K_x$ to zero, and their sum fixes that of $K_t$. The coefficient of $k$ in the
flatness condition gives $[ih,K_t]=-\partial_xK_x$, which fixes the two remaining entries of $K_t$. Thus at
$\ve=0$
\begin{equation}
 \begin{aligned}
 K_x&=\psi\,e+\tpsi\,f,\\
 K_t&=\tfrac i2\bigl(\psi\tpsi\,h+\psi_x\,e-\tpsi_x\,f\bigr),
 \end{aligned}
\end{equation}
and $L$ is the NLS connection~\eqref{eq:LaxNLS}. For the BMN string the connection is
\begin{equation}
 a_0^\ve=\frac{ih\,(k^2\dd t+k\,\dd x)}{1-\ve^2k^2},
\end{equation}
so the double pole of the background~\eqref{eq:a0} is the confluence of the two simple poles of the
string Lax connection at $w=\mp\ve$ with the double pole $y=0$ of $\omega$, see
Figure~\ref{fig:confluence}. Each condition in Eq.~\eqref{eq:bcb} is the limit of one condition of the string: the vanishing of the field at $y=0$, the
simple poles at $y=\mp1$, and the two Virasoro constraints. The edge modes are given by the relative rotation
of the residues at the two zeros of $\omega$. Writing the residue directions as $\Ad_{v_\pm}(ih)$, one has
\begin{equation}
 \psi\,e-\tpsi\,f=2i\lim_{\ve\to0}\frac{\log v_--\log v_+}{2\ve} .
\end{equation}
The NLS system thus arises as a limit of the Lax connection and of the conditions which determine
it, but not of the action.
In the coordinate $k$ the one-form is
\begin{equation}
 \omega=\ve\,\dd k-\frac{\dd k}{\ve k^2} .
\end{equation}
The leading nontrivial term of the string action is the Landau-Lifshitz action (Appendix~\ref{app:string}), and
the NLS one-form of Section~\ref{sec:setting} contributes only at the subleading order. The two Lax pairs are the
limits of one connection in the frames normalized at the two double poles, which is the gauge
equivalence of~\cite{Zakharov:1979jc}.\footnote{A similar relation between the
Heisenberg spin chain and the Gross-Pitaevskii equation was discussed in~\cite{Kaluc:2022vpc}.}

The string connection is also related to the whole AKNS hierarchy, in the spirit of the generating
functions of flows in~\cite{Kamchatnov:2002}. On the two-dimensional plane
\begin{equation}
 t_{2m+1}=\ve^{2m}x,\qquad t_{2m+2}=\ve^{2m}t
 \label{eq:line}
\end{equation}
in the space of times, a solution of the hierarchy gives a local solution of the complexified string
equations, as a formal series in $\ve^2$, and the Virasoro constraints are the normalization of the resolvent
(Appendix~\ref{app:string}).\footnote{We checked this through the order $\ve^6$ by computer algebra.} The involutions allowed by the rule~\eqref{eq:rule} reflect the odd times together with $x$ and the even times together with $t$.
On this plane the odd times are proportional to $\sigma$ and the even ones to $\tau$, so the string
symmetries preserve this plane, and the fixed sets of~\cite{Gahramanov:2026tln} give the
reductions of the whole hierarchy order by order in $\ve$.

\section{Multisoliton limit at a regular spectral point}
\label{sec:regular}

We now hold $\ve$ fixed and magnify a neighborhood of a regular point. On the plane~\eqref{eq:line} the times are the
Taylor coefficients at $k=0$ of
\begin{equation}
 a(k)=\frac{kx+k^2t}{1-\ve^2k^2} .
\end{equation}
We write $k=k_0+\delta$ and $s_m=\partial_k^m a(k_0)/m!$. Removing the Cartan phase generated by $s_0$ leaves $s_1$ and $s_2$ as the leading space and time variables. With $a_1(k)=k/(1-\ve^2k^2)$ one finds
\begin{equation}
 \det\frac{\partial(s_1,s_2)}{\partial(x,t)}
 =\left[(a_1')^2-\tfrac12 a_1a_1''\right]_{k_0}
 =\frac{1}{(1-\ve^2 k_0^2)^3}.
\end{equation}
Hence $s_1$ and $s_2$ are independent coordinates for $|k_0|<1/\ve$. Under the scaling
\begin{equation}
 \delta=\frac\kappa\lambda,\quad s_1=\lambda X,\quad s_2=\lambda^2T,\quad \lambda\to\infty ,
 \label{eq:zoom}
\end{equation}
with $k_0\in\mathbb R$, $|k_0|<1/\ve$, one has $s_m/\lambda^m=O(\lambda^{2-m})$ for $m\geq3$, so the higher phases are suppressed. In particular, for bounded $X$, $T$ and $\kappa$ one has
\begin{equation}
 a(k_0+\kappa/\lambda)-a(k_0)
 =\kappa X+\kappa^2 T+O(\lambda^{-1})
 \label{eq:packetphase}
\end{equation}
by Taylor's formula, since $x,t=O(\lambda^2)$. This is the vacuum phase of the NLS theory. The dependence on the fields is treated below. With the twist
function~\cite{Delduc:2019whp} one has
\begin{equation}
 \begin{gathered}
 \omega=\varphi(k)\,\dd k,\qquad \varphi(k)=\ve-\frac1{\ve k^2},\\
 \lambda\,\omega=\varphi\Bigl(k_0+\frac\kappa\lambda\Bigr)\dd\kappa .
 \end{gathered}
\end{equation}
For $k_0\neq0$ the poles and the zeros of $\omega$ merge at $\kappa=\infty$, and $\lambda\omega$ tends to
$\varphi(k_0)\,\dd\kappa$, a constant multiple of the NLS one-form. For $k_0=0$ one finds
instead that $\lambda^{-1}\omega$ tends to $-\ve^{-1}\dd\kappa/\kappa^2$, the one-form of the Landau-Lifshitz model.
This is a statement about the one-forms. For the fields one has to choose a family of solutions. For $k_0\neq0$ the carrier phase is $a(k_0)$ and the envelope evolves on the slow scales of Eq.~\eqref{eq:zoom}, as in the modulation mechanism for NLS~\cite{Calogero:1991}.

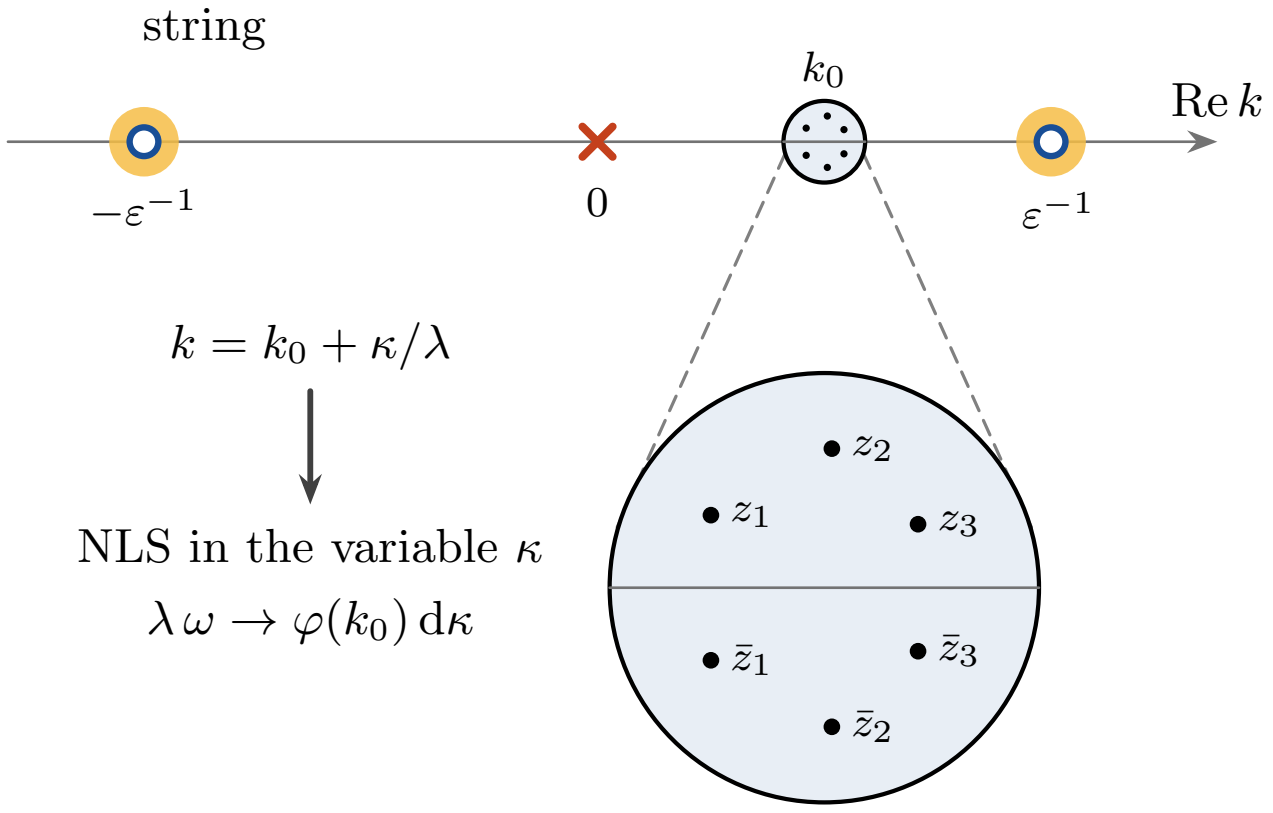
\begin{figure}[t]
\centering
\begin{tikzpicture}
 \draw[axis] (-3.9,0) -- (4.1,0) node[above=3pt,lab,black] {$\mathrm{Re}\,k$};
 \pic at (-3.0,0) {lax}; \pic at (3.0,0) {lax}; \pic at (-3.0,0) {zero}; \pic at (3.0,0) {zero}; \pic at (0,0) {pole};
 \node[slab] at (-3.0,-0.45) {$-\ve^{-1}$}; \node[slab] at (3.05,-0.45) {$\ve^{-1}$}; \node[slab] at (0,-0.4) {$0$};
 \draw[black!50,densely dashed,line width=0.6pt] (1.24,-0.08) -- (0.13,-2.55) (1.76,-0.08) -- (2.87,-2.55);
 \draw[line width=0.8pt,fill=sphcol!70] (1.5,0) circle (0.27);
 \draw[black!55,line width=0.5pt] (1.23,0) -- (1.77,0);
 \foreach \u/\v in {-0.12/0.09,0.02/0.17,0.13/0.08} {\fill (1.5+\u,\v) circle (0.024) (1.5+\u,-\v) circle (0.024);}
 \node[slab] at (1.5,0.48) {$k_0$};
 \node[lab] at (-2.6,0.75) {string};
 \begin{scope}[shift={(1.5,-2.95)}]
  \draw[line width=0.8pt,fill=sphcol!70] (0,0) circle (1.42);
  \draw[black!55,line width=0.5pt] (-1.42,0) -- (1.42,0);
  \foreach \u/\v/\j in {-0.75/0.48/1,0.05/0.92/2,0.62/0.42/3} {\pic at (\u,\v) {sol}; \pic at (\u,-\v) {sol}; \node[slab,right=2pt] at (\u,\v) {$z_{\j}$}; \node[slab,right=2pt] at (\u,-\v) {$\bar z_{\j}$};}
 \end{scope}
 \node[lab] at (-1.9,-1.35) {$k=k_0+\kappa/\lambda$};
 \draw[->,black!75,line width=1.1pt] (-1.9,-1.65) -- (-1.9,-2.4);
 \node[lab,align=center] at (-1.9,-2.95) {NLS in the variable $\kappa$\\[3pt] $\lambda\,\omega\to\varphi(k_0)\,\dd\kappa$};
\end{tikzpicture}
\caption{The limit at a regular point. The dressing poles of the string solution lie at distances of
order $\lambda^{-1}$ from $k_0$, away from the poles and the zeros of $\omega$. In the variable
$\kappa$ they stay at finite positions $z_j$, $\bar z_j$, the poles and zeros of $\omega$ move to $\kappa=\infty$, and
$\lambda\omega$ tends to a constant multiple of $\dd\kappa$.}
\label{fig:packet}
\end{figure}

\paragraph{Solitons with a common carrier.}
Dressing methods give explicit string solitons and their multiparticle generalizations~\cite{Spradlin:Dress,Kalousios:2006xy,Kalousios:Multi}. Here we compute the canonical symplectic form of the string on such solutions, varying all the poles
and norming constants at fixed $\ve>0$ and fixed real $k_0$ with $0<|k_0|<1/\ve$. We dress the BMN vacuum
on the plane~\eqref{eq:line} with
$N$ pairs of simple poles at $k_0+z_j/\lambda$ and $k_0+\bar z_j/\lambda$, in the compact real form, with distinct $z_j$
in the upper half-plane and finite nonzero norming constants $c_j$, see Figure~\ref{fig:packet}. Then, in the coordinates $(z_j,c_j)$,
\begin{equation}
 \begin{gathered}
 \lambda\,\Omega_{\rm string}=-\tfrac12\,\varphi(k_0)\,\Omega_{\rm B}+O(\lambda^{-1}),\\
 \Omega_{\rm B}=i\int\delta\psi\wedge\delta\tpsi\,\dd X ,
 \end{gathered}
 \label{eq:regularlimit}
\end{equation}
uniformly on compact subsets of the data at fixed $N$, and the rescaled envelope converges locally in the slow coordinates to the NLS multisoliton with the data $(z_j,c_j)$. The solitons may overlap in space, but the spectral points $z_j$ must stay distinct.\footnote{The uniform bounds are derived in Appendix~\ref{app:packet}. We also checked Eq.~\eqref{eq:regularlimit} numerically for $N=2$ and $N=3$.}

The coefficient arises as follows. We put $H=ih$ and
\begin{equation}
 a_2(k)=k\,a_1(k),\qquad
 A=a_1'(k_0)=\frac{1+\ve^2k_0^2}{(1-\ve^2k_0^2)^2},
\end{equation}
and compute on the slice $t=0$ with $Y=Ax/\lambda$. After the carrier is removed, the phase of the
$j$-th dressing vector is $z_jY+O(|Y|/\lambda)$. Let $1+m(Y)/\kappa+O(\kappa^{-2})$ be the
expansion of the limiting dressing matrix near $\kappa=\infty$, so that the envelope is $Q=[m,H]$. We define
\begin{equation}
 C=\exp\bigl(-H\,a(k_0)\bigr) .
\end{equation}
The string frame $\tilde g$ is the inverse of the dressing matrix at $\kappa=-\lambda k_0$, conjugated by $C$. Its
variation $\xi=\tilde g^{-1}\delta\tilde g$ and $K_t$ are
\begin{equation}
 \begin{aligned}
 C^{-1}\xi C&=\frac{\delta m}{\lambda k_0}+O(\lambda^{-2}),\\
 C^{-1}K_tC&=-\frac{a_2(k_0)[H,m]}{\lambda k_0}+O(\lambda^{-2}),
 \end{aligned}
\end{equation}
where the error terms are uniform in $Y$, see Appendix~\ref{app:packet}. The string symplectic form,
derived in Appendix~\ref{app:string}, is
\begin{equation}
 \begin{aligned}
 \Omega_{\rm string}=\frac1\ve\int\dd x\,\tr\bigl(&(H+\ve^2K_t)\,\xi\wedge\xi\\
 &-\ve^2\,\delta K_t\wedge\xi\bigr),
 \end{aligned}
\end{equation}
in which both terms contribute because the time derivative acts on the carrier. Using the
cyclicity of the trace,
\begin{equation}
 \tr\bigl([H,\delta m]\wedge\delta m\bigr)=2\tr\bigl(H\,\delta m\wedge\delta m\bigr),
\end{equation}
we find
\begin{equation}
 \begin{aligned}
 \lambda\,\Omega_{\rm string}={}&\frac{1+2\ve^2a_2(k_0)}{\ve k_0^2A}\int\dd Y\,\tr(H\,\delta m\wedge\delta m)\\
 &+O(\lambda^{-1}),
 \end{aligned}
\end{equation}
which equals $(1-\ve^2k_0^2)/(2\ve k_0^2)\,\Omega_{\rm B}$, i.e., Eq.~\eqref{eq:regularlimit}. To identify the slow flow, we define $B_\lambda(z)$ as the $T$ derivative at fixed $X$ of the left side of Eq.~\eqref{eq:packetphase} at $\kappa=z$. The phase is linear in $X$ and $T$, so the same bound gives the slow evolution
\begin{equation}
 c_j\mapsto e^{2iB_\lambda(z_j)T}c_j,\qquad B_\lambda(z)=z^2+O(\lambda^{-1}),
\end{equation}
which tends to the NLS flow. Where the slow flow is Hamiltonian, the contraction of the two-form with its vector field shows that
the differential of the rescaled Hamiltonian has the same limiting factor.\footnote{We do not claim the convergence of the full off-shell
string action.}

\section{Concluding remarks}
\label{sec:concl}

We have shown that the nonlocal reductions of the AKNS flows and of the Hirota-Satsuma system are
fixed sets of involutions of four-dimensional Chern-Simons theories. The singular background fixes
the relative signs of the space-time and spectral reflections, and for the positive flows the order
of the pole gives the selection rule~\eqref{eq:rule}. For the Hirota-Satsuma system the exchange of the
two fields becomes a symmetry on the double cover. The one-form also matters for finite gauge
transformations. For the positive flows and the double cover it is exact, and for fixed temporal endpoints a winding of the gauge
transformation does not contribute to the action, while the one-form of the negative flow pairs with
an integer winding.

For the string we have found two limits with the same Lax connection. In the large-spin limit the
action is that of the Landau-Lifshitz model. When the dressing poles concentrate at a regular point,
one also obtains the canonical NLS symplectic form, with the coefficient given in
Eq.~\eqref{eq:regularlimit}. It would be interesting to extend this result to finite-gap strings, which
requires control of the spectral curve and of the divisor in this limit~\cite{Dorey:Finite,Dorey:Symp}.

For the positive AKNS flows the separate choices of $\omega$ can be replaced by the one-form $\dd z$ with a
background which contains all times~\cite{Gahramanov:2026mf}. It would be interesting to find a similar
description for the Hirota-Satsuma system. It would also be interesting to localize the equivariant action while keeping
track of the auxiliary shift in Eq.~\eqref{eq:hsgauge}. This would allow a comparison with the
Hamiltonian formulations of~\cite{Pazarci:2022zha,Pazarci:2026awk}.

For $S^5$ the leading order gives the vector NLS
system~\cite{Hernandez:2004uw,Stefanski:2004cw,Gahramanov:2026S5}, but the coset involution relates
the frames at $y$ and $1/y$~\cite{Costello:2019tri,Vicedo:2017cge}, and an identification with a reduced
hierarchy would require matching the Pohlmeyer constraints~\cite{Grigoriev:2007bu,Mikhailov:2015aab}.
The one-loop flow of the principal chiral model was computed in the
four-dimensional theory in~\cite{Ashwinkumar:2026fkz}. It would be interesting to extend this to the
one-forms $z^{n-2}\dd z$ and to see whether the involutions remain symmetries of the quantum theory,
as a starting point for the quantization of the nonlocal equations. The discrete Ablowitz-Ladik
reductions would require a lattice version of the construction~\cite{Costello:2017dso}.

\begin{acknowledgments}
This work is supported by the Istanbul Integrability and Stringy Topics Initiative
(\href{https://istringy.org}{istringy.org}). I.G. is also supported by the Bo\u{g}azi\c{c}i University
Research Fund under grant number Y26. The drafting of this paper and the computational
checks were carried out with the assistance of Claude (Anthropic) and ChatGPT (OpenAI).
We thank Anthropic and OpenAI for access to their models through the Claude Team plan for
scientists and the ChatGPT for Academic Researchers program.
\end{acknowledgments}

\appendix
\section{Derivation of the reductions and flows}
\label{app:flows}

\subsection{Classification of the involutions}
Let $\Phi$ act on $\CP$ by an automorphism and on $\Sigma$ by
\begin{equation}
 \begin{gathered}
 t\mapsto m_{11}t+m_{12}x+t_0,\\
 x\mapsto m_{21}t+m_{22}x+x_0 .
 \end{gathered}
\end{equation}
The action is preserved only if $\Phi^*\omega$ is a constant multiple of $\omega$, or of $\bar\omega$. Hence $\Phi$
fixes $z=\infty$, i.e.,
\begin{equation}
 z\mapsto az+b\qquad\text{or}\qquad z\mapsto a\bar z+b .
\end{equation}
Comparing $\Phi^*a_0$ with $\eta\,a_0$ in the holomorphic case gives
\begin{equation}
 \begin{gathered}
 m_{12}=0,\qquad \eta\,a^2m_{11}=1,\\
 \eta\,a\,m_{22}=1,\qquad m_{21}=-2b\,m_{11},
 \end{gathered}
\end{equation}
and the remaining terms, which do not depend on $z$, are removed by a Cartan gauge transformation.
This change of frame does not have to be trivial at the pole. For an involution, $a=\pm1$, and $b=0$ if $a=1$. For $a=-1$ the parameter $b$ is removed by conjugation
with the Galilean boost
\begin{equation}
 G_{b/2}:\ z\mapsto z+\frac b2,\qquad x\mapsto x-b\,t .
\end{equation}
Translations are removed in the reflected directions and vanish in the others. In the
antiholomorphic case the same comparison gives a real $a=\pm1$, and $b$ is real because the shear
$x\mapsto x-2bt$ of $\Sigma$ is real. For $n>2$ both the zero and the pole of $z^{n-2}\dd z$ are fixed, so there
is no spectral translation, and the comparison gives the conditions leading to the rule~\eqref{eq:rule}.

\subsection{Relative action and its boundary variation}
We extend the source term of~\cite{Bittleston:2026tom} to the prescribed principal parts used here. For the treatment of higher jets, defect groups and regularized actions see~\cite{Benini:2020skc,Lacroix:EM,Lacroix:Lectures}. We remove small discs around the poles, keep $a_0$ fixed and use the relative action on the complement $M_r$,
\begin{equation}
 S_{\rm rel}=\frac i{2\pi}\int_{M_r}\omega\wedge
 \tr\left(b\wedge D_0 b+\tfrac23 b\wedge b\wedge b\right),
\end{equation}
where $D_0=\dd+[a_0,\cdot]$. We take the finite part as the radii shrink, in the stated local coordinates. Away from the poles $\omega\wedge F_0=0$. The transgression identity then gives
\begin{equation}
 \begin{aligned}
 S_{\rm rel}={}&S[a_0+b]-S[a_0]\\
 &-\frac i{2\pi}\int_{\partial M_r}\omega\wedge\tr(a_0\wedge b)
 \end{aligned}
\end{equation}
at fixed cutoff, with induced boundary orientation. The subtraction cancels the term linear in $\delta b$ which comes from the singular background. The variation is
\begin{equation}
\begin{aligned}
 \delta S_{\rm rel}={}&\frac i\pi\int_{M_r}\omega\wedge
 \tr(\delta b\wedge F[a_0+b])\\
 &+\frac i{2\pi}\int_{\partial M_r}\omega\wedge
 \tr(b\wedge\delta b).
\end{aligned}
\end{equation}
For variations compactly supported on $\Sigma$ the last integral reduces to the pairing of jets used below. The same holds at the two simple poles, where the conditions~\eqref{eq:bcneg} kill the pairing, and on the equivariant cover. The reflections preserve the prescription, with complex conjugation in the antilinear case.

\subsection{Lax connection of the \texorpdfstring{$n$}{n}-th flow}
At the pole of order $n$ the boundary term of the variation pairs the jets $b^{(i)}_t$ and $b^{(j)}_x$
with $i+j=n-1$, and the condition~\eqref{eq:bcn} kills all pairings, so it is Lagrangian. We normalize
the frame $\hat g$ near $w=0$ by $\hat g(0)=\mathbf 1$ and put
\begin{equation}
 \begin{gathered}
 \cU(k)=\hat g\,ih\,\hat g^{-1}=ih+\sum_{j\ge1}\cU_j\,k^{-j},\\
 \cU^2=-1 .
 \end{gathered}
\end{equation}
Away from $w=0$ the connection is holomorphic, also at the zero of $\omega$ by assumption, so $L_t$ and $L_x$ are polynomials in $k$. Near $w=0$
\begin{equation}
 L_t=k^n\,\cU+\mathcal R,\qquad \mathcal R=\hat g\,b_t\,\hat g^{-1}-\partial_t\hat g\,\hat g^{-1},
\end{equation}
where $\mathcal R$ is regular and vanishes at $w=0$ because $b^{(0)}_t=0$. Hence $L_t-(k^n\cU)_+$ is a polynomial
which vanishes at $k=\infty$, and similarly for $L_x$, so that
\begin{equation}
 L_t=(k^n\cU)_+,\qquad L_x=(k\,\cU)_+=ikh+Q .
\end{equation}
The covariant derivative
\begin{equation}
 \partial_x\cU+[L_x,\cU]=\hat g\,[b_x,ih]\,\hat g^{-1}=O(w^{n-1})
\end{equation}
gives, together with $\cU^2=-1$, the recursion of the AKNS resolvent $\cU^{\rm A}$~\cite{Faddeev:1987ph}
up to the order $k^{-(n-1)}$. Thus
\begin{equation}
 L_t=(k^n\,\cU^{\rm A})_++\Delta,
\end{equation}
where $\Delta$ is off-diagonal and independent of $k$. The component of order $k$ of the curvature is
$[ih,\Delta]$, so $\Delta=0$ and Eq.~\eqref{eq:Lflow} follows.\footnote{We also checked this for $n=2,\dots,5$ by
computer algebra.}

\section{Gauge transformations and surface charges}
\label{app:gauge}

A transformation which preserves the prescribed singularity can still act on the physical fields. The surface term in the Gauss generator decides whether it is a gauge transformation or a symmetry. We take $x$ periodic, with period $\ell$, and regular, field-independent group germs, holomorphic in the local spectral coordinate. On the real line the same calculation applies when the terms at spatial infinity vanish.

We use $a^g=g^{-1}ag+g^{-1}\dd g$ and $\delta_\epsilon a=D_a\epsilon$, and we suppress the overall normalization of the Gauss generator. The Hamiltonian treatment of pole terms~\cite{Vicedo:Gaudin} gives the surface variation on the bulk constraint surface,
\begin{equation}
 \delta Q_\epsilon=\sum_p\int_0^\ell\dd x\,
 \mathop{\rm Res}_p\omega\,\tr(\epsilon\,\delta b_x).
 \label{eq:charge}
\end{equation}
The relative subtraction has no time derivatives and does not change this term. We call the transformations which preserve the boundary conditions the stabilizer of these
conditions. An element of the stabilizer is proper if this pairing vanishes for all allowed boundary
variations. The charge is set to zero on the background. An element with a nonzero pairing is a
candidate for a global symmetry.

We also check the invariance off shell. For an element of the stabilizer the boundary term in the variation of $S_{\rm rel}$ vanishes by isotropy. The Bianchi identity reduces the remaining variation to the integral of $\mathop{\rm Res}\omega\,\tr(\epsilon F_{tx})$. Let $D^0$ be the covariant derivative of the background. Up to total derivatives on $\Sigma$, the integrand inside the trace is
\begin{equation}
 -(D_t^0\epsilon)b_x+(D_x^0\epsilon)b_t
       +\epsilon[b_t,b_x].
 \label{eq:wardjets}
\end{equation}
For the separate conditions of Eq.~\eqref{eq:bcn}, the first two products start at order $w^n$, since $D_t^0\epsilon=O(w)$ and $D_x^0\epsilon=O(w^{n-1})$. The last product has the same bound. The same argument works at the triple pole of Appendix~\ref{app:sp4}. At the simple poles with the conditions~\eqref{eq:bcneg} each product contains one vanishing factor. For proper transformations the temporal endpoint term is zero by Eq.~\eqref{eq:charge}. Thus a path of proper transformations preserves the relative action, also off shell.

\paragraph{Positive AKNS flows.}
We put $H=ih$ and decompose $\epsilon=d\,h+P$ with $P$ off-diagonal. The full infinitesimal stabilizer of Eq.~\eqref{eq:bcn} is
\begin{equation}
 \begin{aligned}
 P&=O(w^{n+1}),\qquad d=\sum_{j\ge0}d_j w^j,\\
 \partial_x d_j&=0\quad(0\le j\le n-2),\qquad
 \partial_t d_0=0 .
 \end{aligned}
 \label{eq:AKNSstab}
\end{equation}
Indeed, on the vacuum an off-diagonal coefficient of order $j\le n$ gives the term $(-1)^n[H,P_j]w^{j-n}$ in the time component. No derivative can cancel it, and $\operatorname{ad}_H$ is invertible on the root spaces. The Cartan projection gives the conditions on $d_j$. The conditions are also sufficient, since commutation with a regular parameter preserves the orders of the fluctuations. For a finite $SL_2$ germ one finds in the same way $g=D\,(1+O(w^{n+1}))$, where $D$ is diagonal, $D(0)$ is constant on $\Sigma$ and $\partial_x\log D=O(w^{n-1})$.

Since $\omega=(-1)^{n-2}w^{-n}\dd w$, only one coefficient survives in the charge,
\begin{equation}
 Q_\epsilon=(-1)^{n-2}d_0
 \int_0^\ell\dd x\,\tr(h b_x^{(n-1)}).
\end{equation}
The proper transformations therefore have $d_0=0$. The remaining constant Cartan rotations act on the two root fields with opposite weights and give a global symmetry. In particular the first off-diagonal frame jet cannot be gauged away.

\paragraph{Mixed boundary condition for NLS.}
The fluctuation conditions in Eq.~\eqref{eq:bcb} allow $P=O(w^2)$ and constant $d_0$. The coefficient $P_2$ contributes $[H,P_2]$ to $b_t^{(0)}$ and $-[H,P_2]$ to $b_x^{(1)}$, and these cancel in the mixed condition. The first two terms of Eq.~\eqref{eq:wardjets} cancel in the residue by the mixed pairing. Since $\epsilon^{(0)}=d_0h$, only the Cartan component of $[b_t^{(0)},b_x^{(1)}]$ enters the last term. It vanishes because the off-diagonal parts of $b_t^{(0)}$ and $b_x^{(1)}$ are opposite to each other and $b_t^{(0)}$ has no Cartan part. The charge again tests only $d_0$, and $d_0=0$ gives precisely the gauge parameters of Eq.~\eqref{eq:bcb}. The separate $n=2$ condition instead requires $P=O(w^3)$. Thus the two boundary conditions are different, although they give the same Lax pair.

\paragraph{Negative flow.}
Let $s=1/z$ at infinity and $s=z$ at zero. At infinity $b_x$ must stay regular and $b_t$ must vanish. The
simple pole of $a_{0x}$ requires $[h,\epsilon^{(0)}]=0$, and then the second requirement gives
$\partial_td_0=0$. At zero the roles of $t$ and $x$ are exchanged. The stabilizers are thus
\begin{equation}
 P=O(s),\qquad d_0=\begin{cases}d_\infty(x)&\text{at } z=\infty,\\ d_{\rm o}(t)&\text{at } z=0.\end{cases}
 \label{eq:negstab}
\end{equation}
At zero $\delta b_x^{(0)}=0$, so the charge~\eqref{eq:charge} vanishes and $d_{\rm o}(t)$ is a gauge
parameter. It shifts the Cartan part of $b_t|_0$ by $\partial_td_{\rm o}$ and can be used to remove it. At
infinity the charge is
\begin{equation}
 Q_\epsilon=-\int_0^\ell\dd x\,d_\infty(x)\,\tr\bigl(h\,b_x|_\infty\bigr).
\end{equation}
The transformations $d_\infty(x)$ are
therefore chiral symmetries and not gauge transformations, and the Cartan part of $b_x|_\infty$ is their
conserved current. The sector of Section~\ref{sec:flows} is the one in which this current vanishes. This sector
is preserved by constant $d_\infty$. The two poles are treated differently here because the charge is
defined on a slice of constant $t$. On a slice of constant $x$ they are exchanged.

\paragraph{Finite transformations and winding.}
We take globally defined smooth gauge maps on the product with the discs removed, regular at the zeros of $\omega$, with periodic space and equal to one near the initial and final times. A proper based germ with the same endpoint conditions has a logarithm in a collar of the pole. Multiplying the logarithm by a radial cutoff, which respects equivariance on the cover, gives an extension connected to the identity through proper transformations, and this extension leaves the action invariant. Any other extension differs from it by a map $\mathsf g$ which equals one in a smaller collar. For this map all boundary terms vanish, and with $\theta=\mathsf g^{-1}\dd\mathsf g$ the possible remaining change is
\begin{equation}
 \Delta S_{\rm rel}=-\frac{i}{6\pi}
 \int_{M_r}\omega\wedge\tr(\theta^3).
 \label{eq:bulkperiod}
\end{equation}
The three-form $\tr(\theta^3)$ is closed. For the positive flows and the double cover $\omega=\dd f$ with
\begin{equation}
 f_{\rm AKNS}=\frac{z^{n-1}}{n-1},
 \qquad f_{\rm HS}=\frac{z^2}{2}.
\end{equation}
Both primitives are single valued, and the second is even under the covering involution. Hence the integrand is exact and the integral vanishes, for all such extensions. For $\omega=\dd z/z$ the primitive is multivalued, as in the cylinder reduction of~\cite{Costello:2019tri}, where the period of $\omega$ determines the level of the three-dimensional Chern-Simons theory. The collar construction works independently at both ends. We put $z=\exp(r+i\phi)$, so that $\omega=\dd r+i\,\dd\phi$ and the part with $\dd r$ integrates to zero. Let $Y_\phi$ be the slice of fixed angle, with $\dd\phi$ placed first in the product orientation. With the fundamental trace on $SL_2(\mathbb C)$,
\begin{equation}
 m=\frac{1}{24\pi^2}\int_{Y_\phi}\tr(\theta^3)
 \in\mathbb Z,\qquad
 \Delta S_{\rm rel}=8\pi^2 m .
\end{equation}
Indeed, $\mathsf g=1$ near the boundary of the slice, and $SL_2(\mathbb C)$ retracts to $SU(2)$, where the normalized three-form integrates to one up to orientation. The integer does not depend on $\phi$, and every value is realized. Thus strict invariance of the classical action requires zero relative winding in this sector.

\section{Derivation of the Hirota-Satsuma system}
\label{app:sp4}

\subsection{Equivariant \texorpdfstring{$\mathfrak{sp}_4$}{sp4} theory and Lax connection}

We split $\mathbb C^4=\mathbb C^2\oplus\mathbb C^2$ and consider
\begin{equation}
 \begin{gathered}
 U=\begin{pmatrix}X_1&F\\ \zeta F&X_2\end{pmatrix},\\
 X_i=\begin{pmatrix}p_i&1\\ q_i&-p_i\end{pmatrix},\qquad F=\begin{pmatrix}0&0\\1&0\end{pmatrix} .
 \end{gathered}
 \label{eq:Ublock}
\end{equation}
The first component of a solution of $(\partial_x-U)\Psi=0$ obeys
\begin{equation}
 \begin{gathered}
 (\partial^2-W_2)(\partial^2-W_1)\,\psi_1=\zeta\,\psi_1,\\
 W_i=\partial_xp_i+p_i^2+q_i ,
 \end{gathered}
 \label{eq:factorW}
\end{equation}
so every connection of this form has a factorized scalar operator. The form~\eqref{eq:Ublock} lies
in the algebra
\begin{equation}
 \mathfrak g_{\rm tw}=\left\{\begin{pmatrix}A&B\\-\zeta\,\mathrm{adj}B&D\end{pmatrix}:\
 \begin{gathered}A,D\in\mathfrak{sl}_2[\zeta],\\ B\in\mathfrak{gl}_2[\zeta]\end{gathered}\right\} .
\end{equation}
On the double cover $\zeta=z^2$ the conjugation by $\mathrm{diag}(z,z,1,1)$ maps it onto the
equivariant polynomials with values in $\mathfrak{sp}_4$, defined with respect to
\begin{equation}
 \mathrm{diag}(j,j),\qquad j=\begin{pmatrix}0&1\\-1&0\end{pmatrix}.
\end{equation}
This gives the twisted algebra used in the main text.

In the four-dimensional theory we take $w=1/z$, so that
\begin{equation}
 \omega=z\,\dd z=-\frac{\dd w}{w^3},\qquad a_0=-\Lambda\,\dd x-\beta\Lambda^3\dd t,
\end{equation}
with
\begin{equation}
 \begin{gathered}
 \Lambda=N+zK,\\
 N=E_{12}+E_{34},\qquad K=E_{23}+E_{41}.
 \end{gathered}
\end{equation}
At the triple pole the residue of the boundary term pairs $b^{(0)}$ with $b^{(2)}$ and $b^{(1)}$ with
itself, so the condition
\begin{equation}
 b^{(0)}_t=b^{(0)}_x=0,\qquad b^{(1)}_x=0
\end{equation}
is Lagrangian. By equivariance the even jets of the frame $\hat g=\exp(wB_1+w^2B_2+\dots)$ are block
diagonal and the odd ones are block off-diagonal,
\begin{equation}
 B_1=\begin{pmatrix}0&C\\-\mathrm{adj}\,C&0\end{pmatrix},\qquad C=\begin{pmatrix}c_0&c_1\\c_2&c_3\end{pmatrix} .
\end{equation}
The Lax connection is equivariant and polynomial in $z$, of degree one in $L_x$ and two in $L_t$.
The pole terms and $b^{(0)}=0$ fix its coefficients in terms of the jets. The condition
$b^{(1)}_x=0$ gives
\begin{equation}
 c_3=c_0-c_1^2+\partial_xc_1 ,
 \label{eq:c3}
\end{equation}
and fixes three of the six entries of $B_2$ in terms of the other jets. Two of the remaining entries
are gauge directions, and the third one and $c_2$ enter only $L_t$. Flatness determines the combinations needed for the flow, with the integration function in $\partial_x c_2$ dropping out of $u_t,v_t$. One finds
\begin{equation}
 L_x=\begin{pmatrix}-c_1&-1&0&0\\-2c&c_1&-z&0\\0&0&-c_1&-1\\-z&0&2c_0&c_1\end{pmatrix},
\end{equation}
where $c=c_3$ is given by Eq.~\eqref{eq:c3}. Up to the conjugation by $\mathrm{diag}(z,z,1,1)$, $-L_x$ is of the form~\eqref{eq:Ublock} with
$p_1=p_2=c_1$, and Eq.~\eqref{eq:factorW} gives the operator $(\partial^2+u)(\partial^2+v)$ with
\begin{equation}
 u=2c_0-c_1^2-\partial_xc_1,\qquad v=c_1^2-2c_0-3\,\partial_xc_1 .
\end{equation}
For the time component we write $\Lambda^3=z^2F_2+zF_1$, with $F_2=KNK$ and $F_1=NKN$. The projection of $-\beta\Ad_{\hat g}\Lambda^3$ onto the nonnegative powers of $z$ gives
\begin{equation}
 \begin{aligned}
 -\frac1\beta\,L_t={}&z^2F_2+z\bigl(F_1+[B_1,F_2]\bigr)+[B_2,F_2]\\
 &+[B_1,F_1]+\tfrac12\bigl[B_1,[B_1,F_2]\bigr] .
 \end{aligned}
\end{equation}
The derivative of the normalized frame starts at order $z^{-1}$. In the constant curvature coefficient the diagonal entries eliminate the remaining combination of $B_2$ and give $\partial_t c_1$. The lower left entries of the two diagonal blocks then determine $\partial_t c_0$ and the auxiliary equation for $c_2$. Substitution into $u_t$ and $v_t$ gives Eq.~\eqref{eq:HS}. The
block swap $P$ lies in $Sp_4$, commutes with $\Lambda$, and acts on $L_x$ as
\begin{equation}
 c_0\mapsto c_1^2-c_0-\partial_xc_1 ,
\end{equation}
which exchanges $u$ and $v$. The matrix $D_-=\mathrm{diag}(i,-i,i,-i)$ is symplectic and satisfies
\begin{equation}
 D_-\Lambda D_-^{-1}=-\Lambda ,
\end{equation}
which gives the lifts $PD_{\rho_x}$ of the reflections used in the main text.

\subsection{Gauge transformations on the double cover}
\label{app:HSgauge}
On the double cover the stabilizer also contains a parameter which depends on time. We set $A=E_{21}$
and $B=E_{43}$, so that $F_2=A+B$, and take $\beta\ne0$. We write the equivariant parameter as $\epsilon=U+wV+w^2W+O(w^3)$ with even, odd and even blocks as for the frame. Preservation of the vacuum is equivalent to
\begin{equation}
 \begin{gathered}
 [K,U]=0,\qquad [F_2,U]=0,\\
 [F_2,V]+[F_1,U]=0,\\
 U_x=[N,U]+[K,V],\\
 V_x=[N,V]+[K,W],\\
 U_t=\beta\bigl([F_2,W]+[F_1,V]\bigr).
 \end{gathered}
 \label{eq:coverstab}
\end{equation}
These conditions suffice for arbitrary allowed $b$, since conjugation preserves its orders. The first line gives $U=r_1A+r_2B$ with scalar functions $r_1$ and $r_2$. The next two lines imply
$r_1=r_2$ and $\partial_xr_1=-\partial_xr_2$, hence $U=r(t)F_2$ and $V=rF_1+pK$. With $H_4=\mathrm{diag}(1,-1,1,-1)$ the last two equations give
\begin{equation}
 W=pN+\frac{\dot r}{2\beta}H_4+fA+gB,\qquad p_x=\frac{\dot r}\beta .
\end{equation}
Periodicity forces $\dot r=0$, and the same follows for bounded jets on the whole line. Hence the infinitesimal stabilizer is
\begin{equation}
 \begin{aligned}
 \epsilon={}&r\,w^2\Lambda^3+p(t)\,w^2\Lambda\\
 &+w^2(fA+gB)+O(w^3),
 \end{aligned}
 \label{eq:hsgauge}
\end{equation}
where $r$ is constant, $f$ and $g$ are arbitrary functions of $x$ and $t$, and the remainder is restricted only by equivariance. Since $\omega=-w^{-3}\dd w$, the sole possible charge is
\begin{equation}
 Q_\epsilon=-r\int_0^\ell\dd x\,\tr\bigl(F_2\,b_x^{(2)}\bigr).
\end{equation}
It is nontrivial on the boundary data, as the allowed variation $E_{12}$ pairs with $F_2$. The proper algebra has $r=0$. In addition to the two arbitrary entries of $B_2$, it contains the spatially constant mode $p(t)$. Right multiplication of the frame by $\exp(p(t)w^2\Lambda)$ shifts $c_2$ by $p(t)$ while leaving $c_0,c_1$ unchanged. This transformation commutes with the background, and its time derivative has no polynomial part in $z$. Thus both Lax components and the fields $u,v$ are insensitive to this mode. With gauge transformations fixed at spatial infinity this shift is excluded.

The finite stabilizer is obtained by exponentiation, up to the center. Indeed, the leading matrix commutes with $F_2$ and $K$, so up to a sign it is unipotent, and the logarithm of the germ satisfies Eq.~\eqref{eq:coverstab}.

\section{String action, AKNS hierarchy and symplectic form}
\label{app:string}

In the variables~\eqref{eq:coords} the string action is, exactly in $\ve$,
\begin{equation}
 \begin{gathered}
 -\frac12\int\dd\tau\,\dd\sigma\,\tr(J_+J_-)=\int\dd t\,\dd x\;\mathcal I_\ve,\\
 \mathcal I_\ve=\frac1{\ve^3}+\frac1\ve\Bigl(-i\tr(hK_t)+\frac12\tr K_x^2\Bigr)-\frac\ve2\tr K_t^2 .
 \end{gathered}
 \label{eq:Sexact}
\end{equation}
The first term of $\mathcal I_\ve$ is a constant. The Virasoro constraints give $\tr(hK_x)=0$ at $\ve=0$, and then the
term of order $\ve^{-1}$ is the Landau-Lifshitz action, and not the localized action~\eqref{eq:SNLS}. In the
frame which is trivial at $k=0$, i.e., in the original string frame, the connection at $\ve=0$ is the
Landau-Lifshitz Lax pair for $S=\tilde g\,h\,\tilde g^{-1}$, and $\tilde g$ relates the two frames~\cite{Zakharov:1979jc}.

The AKNS hierarchy is the flat connection
\begin{equation}
 \dd+\sum_nV_n\,\dd t_n,\qquad V_n=(k^n\cU)_+ ,
\end{equation}
where the resolvent $\cU=ih+O(k^{-1})$ satisfies~\cite{Faddeev:1987ph}
\begin{equation}
 \cU^2=-1,\qquad \dd\cU=\Bigl[\cU,\sum_nV_n\dd t_n\Bigr] .
\end{equation}
The light-cone components $L_\pm=\ve^2L_t\pm\ve L_x$ of Eq.~\eqref{eq:exactk} are
\begin{equation}
 L_\pm=\frac{ih+K_\pm}{1\mp\ve k}-ih .
\end{equation}
Expanding $1/(1\mp\ve k)$ in $\ve k$, one finds that on the plane~\eqref{eq:line} the connection $\sum_nV_n\dd t_n$ is
the string connection with
\begin{equation}
 \tilde g^{-1}J_\pm\tilde g=ih\pm\ve K_x+\ve^2K_t=\cU(\pm1/\ve) .
 \label{eq:resolvent}
\end{equation}
The string equations follow from the zero curvature equations of the hierarchy, and the Virasoro
constraints $\tr J_\pm^2=-2$ are the identity $\cU^2=-1$ at $k=\pm1/\ve$.

For the symplectic form, let $M(k)$ be the dressing matrix of a solution on the plane~\eqref{eq:line}, normalized by
$M(\infty)=\mathbf 1$, so that
\begin{equation}
 \cU=M\,ih\,M^{-1},\qquad \partial_nM\,M^{-1}=(k^n\cU)_- .
\end{equation}
The symplectic potential of the action~\eqref{eq:Sexact} is
\begin{equation}
 \begin{gathered}
 \Theta=-\frac1\ve\int\dd x\,\tr\bigl((ih+\ve^2K_t)\,\xi\bigr),\\
 \xi=\tilde g^{-1}\delta\tilde g .
 \end{gathered}
\end{equation}
Residue formulas for soliton symplectic structures have a long history~\cite{Krichever:1997sq}. For the canonical and alternative string symplectic structures and the spectral description of strings on $\mathbb R_t\times S^3$, see~\cite{Mikhailov:Bi,Dorey:Symp}. The residue argument below holds for meromorphic dressing data when the endpoint terms in spatial integrations by parts are zero. For variable asymptotic phases in Appendix~\ref{app:packet} we use instead the canonical density obtained by varying Eq.~\eqref{eq:Sexact}. On a slice the symplectic form of the four-dimensional theory localizes at the poles of the
one-form~\cite{Delduc:2019whp},
\begin{equation}
 \begin{gathered}
 \Omega[\omega]=-\sum_p\mathop{\mathrm{Res}}_{k=p}\,\omega\,\Phi,\\
 \Phi=\frac12\int\dd x\,\tr(\delta L_x\wedge\mu),
 \end{gathered}
\end{equation}
with $\mu=\delta M\,M^{-1}$, where we used $D_x\mu=-\delta L_x$ for the frame $M$. Since $\Phi=O(k^{-2})$ at
$k=\infty$, only the double pole $k=0$ of $\omega$ contributes, and
\begin{equation}
 \delta\Theta=\frac1\ve\,\partial_k\Phi\big|_{k=0} .
\end{equation}
On the other hand, $\omega\Phi$ is regular at the zeros $k=\pm1/\ve$ of $\omega$, which are the poles of the Lax
connection. Let $q$ run over the singularities of $M$ and $M^{-1}$. We define
\begin{equation}
 \begin{aligned}
 \Omega^{(0)}&=-2\sum_q\mathop{\mathrm{Res}}_{k=q}\,\Phi\,\dd k,\\
 \Omega^{(2)}&=-\sum_q\mathop{\mathrm{Res}}_{k=q}\,\Phi\,\frac{\dd k}{k^2} .
 \end{aligned}
\end{equation}
The residue theorem gives $\delta\Theta=\sum_q\mathop{\mathrm{Res}}_{k=q}\,\omega\,\Phi$, so that
\begin{equation}
 \Omega_{\rm string}=\delta\Theta=\frac1\ve\,\Omega^{(2)}-\frac\ve2\,\Omega^{(0)} .
 \label{eq:Omegastring}
\end{equation}
For the
first flow $L_x=ikh+Q$ the residues at $k=\infty$ and at $k=0$ give, up to
total derivatives, the densities
\begin{equation}
 \omega^{(0)}_1=i\,\delta\psi\wedge\delta\tpsi,\qquad \omega^{(2)}_1=i\tr(h\,\xi\wedge\xi) .
\end{equation}
Written in terms of $\xi$ and $K_t$, Eq.~\eqref{eq:Omegastring} is the expression for $\Omega_{\rm string}$ used
in the main text.

\section{Uniform bounds for the multisoliton limit}
\label{app:packet}

We set $d=1/\lambda$ and $\theta_j=a(k_0+dz_j)-a(k_0)$, and define
\begin{equation}
 \begin{gathered}
 v_j=\begin{pmatrix}e^{-i\theta_j}\\c_j\,e^{i\theta_j}\end{pmatrix},\qquad V=(v_1,\dots,v_N),\\
 G_{ij}=\frac{i\,v_i^\dagger v_j}{z_j-\bar z_i} .
 \end{gathered}
\end{equation}
In the carrier frame the dressing matrix is
\begin{equation}
 \begin{gathered}
 D_d(\kappa)=1-iVG^{-1}(\kappa-Z^\dagger)^{-1}V^\dagger,\\
 Z=\mathrm{diag}(z_1,\dots,z_N).
 \end{gathered}
 \label{eq:gramdress}
\end{equation}
One has $D_d(z_j)v_j=0$, and the identity
\begin{equation}
 GZ-Z^\dagger G=iV^\dagger V
\end{equation}
gives $D_d(\bar\kappa)^\dagger=D_d(\kappa)^{-1}$. The dressing matrix of Appendix~\ref{app:string} is $M=CD_dC^{-1}$, up to a
scalar factor which makes its determinant equal to one, and the string frame is $\tilde g=M(0)^{-1}$. The scalar factor depends only on the $z_j$, and it
drops out of the two-form.

The key point is that $G$ stays invertible, uniformly in $Y$ and $d$, also through collisions of the
solitons in space. For any nonzero vector $\varrho$,
\begin{equation}
 \varrho^\dagger G\varrho=\int_0^\infty\Bigl\|\sum_j\varrho_jv_je^{iz_js}\Bigr\|^2\dd s>0 ,
\end{equation}
since the functions $v_je^{iz_js}$ with distinct $z_j$ are linearly independent.

\paragraph{Limit of the dressed connection.}
Define $\theta_d(\kappa)=a(k_0+d\kappa)-a(k_0)$. On compact sets of the slow coordinates, Eq.~\eqref{eq:packetphase} and positivity imply convergence of $D_d$ and its first space-time derivatives to the dressing matrix $D_0$ built with $\theta_0=\kappa X+\kappa^2T$. Here the subscript zero denotes the limit in $d$. Away from the fixed dressing points the connection in the carrier frame is
\begin{equation}
 L^{(d)}=D_d H D_d^{-1}\dd\theta_d
             -(\dd D_d)D_d^{-1},
\end{equation}
where $\dd$ acts on $X,T$. At $z_j$ the possible residue vanishes because differentiating $D_d(z_j)v_j=0$ gives
$(\dd D_d)(z_j)v_j=D_d(z_j)Hv_j\dd\theta_j$. Reality removes the conjugate pole. The limiting connection thus has no finite poles. Its polynomial part at infinity is
\begin{equation}
 L_X^{(0)}=\kappa H+Q,\qquad
 L_T^{(0)}=\kappa^2H+\kappa Q+U_2,
\end{equation}
where $Q=[m,H]$ and $U_2$ is the second inverse-power coefficient of $D_0 H D_0^{-1}$. Squaring this resolvent fixes the diagonal of $U_2$, while flatness fixes its off-diagonal part through $[H,U_2]=-\partial_X Q$. This is Eq.~\eqref{eq:LaxNLS}. To integrate over the whole spatial slice we also need uniform estimates, which we derive next.

\paragraph{Uniform estimates.}
At $t=0$ one has
$\theta_j=\gamma_jY$, with the frequencies
\begin{equation}
 \gamma_j=\frac{a_1(k_0+dz_j)-a_1(k_0)}{Ad}=z_j+O(d) ,
\end{equation}
whose imaginary parts are bounded below on compact sets of the data. We write $V=V_\pm E_\pm$, where
$E_+=\mathrm{diag}(e^{-i\gamma_jY})$ and $E_-=\mathrm{diag}(c_je^{i\gamma_jY})$, so that the columns of $V_+$ tend to
$(1,0)^T$ at $Y\to+\infty$ and those of $V_-$ tend to $(0,1)^T$ at $Y\to-\infty$, with exponentially small
corrections. Then
\begin{equation}
 \begin{gathered}
 G=E_\pm^\dagger\,G_\pm\,E_\pm,\qquad G_\pm\to G^{(\infty)},\\
 G^{(\infty)}_{ij}=\frac i{z_j-\bar z_i},
 \end{gathered}
\end{equation}
where $G^{(\infty)}$ is the Cauchy matrix of the points $z_j$, which is positive definite. Since $E_\pm^\dagger$ commutes with $(\kappa-Z^\dagger)^{-1}$, all exponential prefactors cancel from Eq.~\eqref{eq:gramdress}. Since $G^{(\infty)}$ is positive definite, $G_\pm$ is uniformly invertible for $\pm Y\geq Y_0$, and on the compact interval $|Y|\le Y_0$ positivity
and continuity in $(Y,d)$ give the same bound. Thus the dressing matrix is bounded uniformly in $Y$ and small $d$ away from its spectral poles. At $Y\to\pm\infty$ it tends to diagonal matrices, and the differences are built
from the decaying exponentials $e^{\pm2i\gamma_jY}$. Hence, after subtraction of these limits, the dressing matrix
and a finite number of its derivatives in the data are bounded by
\begin{equation}
 \mathrm{const}\cdot(1+|Y|)^p\,e^{-\eta|Y|},\qquad \eta>0 ,
\end{equation}
where the polynomial factor comes from derivatives of the exponentials with respect to $z_j$.

At the string evaluation point $\kappa=-k_0/d$,
\begin{equation}
 \begin{gathered}
 D_d(-k_0/d)=1-\frac d{k_0}\,m_d+O(d^2),\\
 m_d=-iVG^{-1}V^\dagger ,
 \end{gathered}
\end{equation}
uniformly, since $Z$ is bounded. We use
\begin{equation}
 \begin{gathered}
 \xi=-\delta M(0)\,M(0)^{-1},\\
 K_t=-\partial_tM(0)\,M(0)^{-1},\\
 \partial_t\theta_j=O(d),\qquad C^{-1}\partial_tC=-H\,a_2(k_0),
 \end{gathered}
\end{equation}
which give the expansions of $\xi$ and $K_t$ in the main text. Their remainders decay in $Y$, except
for the limits of $\xi$ at $Y\to\pm\infty$. These limits are diagonal, and they drop out of the two-form.
Indeed, for diagonal $\xi_\pm$ the term $\tr(H\xi_\pm\wedge\xi_\pm)$ vanishes, since each diagonal entry is
wedged with itself, and the mixed terms contain one decaying factor. The error in the density of the
two-form is thus $O(d^3)(1+|Y|)^pe^{-\eta|Y|}$. The Jacobian $\dd x=\dd Y/(Ad)$ together with the factor
$\lambda$ leaves an error $O(d)$, which proves Eq.~\eqref{eq:regularlimit}. For bounded slow times the rational Taylor remainder in $B_\lambda$ and its data derivatives is uniformly $O(d)$ on compact spectral sets. The evolved norming constants therefore remain in a compact subset of $\mathbb C^*$, and the same Gram argument gives local convergence of the envelope and its first data derivatives.

\bibliographystyle{apsrev4-2}
\bibliography{Nonlocal_4dCS_v5}

@article{Ablowitz:2013,
  author  = {Ablowitz, Mark J. and Musslimani, Ziad H.},
  title   = {{Integrable Nonlocal Nonlinear Schr\"odinger Equation}},
  journal = {Phys. Rev. Lett.},
  volume  = {110},
  pages   = {064105},
  year    = {2013},
  doi     = {10.1103/PhysRevLett.110.064105}
}

@article{AM:2017,
  author  = {Ablowitz, Mark J. and Musslimani, Ziad H.},
  title   = {{Integrable Nonlocal Nonlinear Equations}},
  journal = {Stud. Appl. Math.},
  volume  = {139},
  pages   = {7},
  year    = {2017},
  doi     = {10.1111/sapm.12153}
}

@article{Ablowitz:2018ayz,
    author = "Ablowitz, Mark J. and Musslimani, Ziad H.",
    title = {{Integrable nonlocal $\mathcal{PT}$ symmetric and reverse space-time nonlinear Schr{\"o}dinger equations}},
    doi = "10.1007/978-981-13-1247-2_17",
    journal = "Springer Tracts Mod. Phys.",
    volume = "280",
    pages = "493--512",
    year = "2018",
}

@article{Ablowitz:2021kzd,
    author = "Ablowitz, Mark J. and Musslimani, Ziad H.",
    title = "{Integrable space-time shifted nonlocal nonlinear equations}",
    doi = "10.1016/j.physleta.2021.127516",
    journal = "Phys. Lett. A",
    volume = "409",
    pages = "127516",
    year = "2021",
}

@unpublished{Pazarci:2026uqh,
    author = "Pazarci, Ali and Ghazanfari, Nadir and Gahramanov, Ilmar",
    title = "{Generalized Hamiltonian formalism for spatially nonlocal nonlinear differential equations}",
    eprint = "2609.22066",
    archivePrefix = "arXiv",
    primaryClass = "math-ph",
    year = "2026",
}

@article{Gurses:2020kve,
    author = {G{\"u}rses, Metin and Pekcan, Asl{\i}},
    title = "{Nonlocal KdV equations}",
    doi = "10.1016/j.physleta.2020.126894",
    journal = "Phys. Lett. A",
    volume = "384",
    pages = "126894",
    year = "2020",
}

@unpublished{Bittleston:2026tom,
    author = "Bittleston, Roland",
    title = {{Non-Linear Schr{\"o}dinger and Korteweg-de Vries from 4d Chern-Simons Theory}},
    eprint = "2611.39230",
    archivePrefix = "arXiv",
    primaryClass = "hep-th",
    year = "2026",
}

@article{Costello:2017dso,
    author = "Costello, Kevin and Witten, Edward and Yamazaki, Masahito",
    title = "{Gauge Theory and Integrability, I}",
    eprint = "1709.09993",
    archivePrefix = "arXiv",
    primaryClass = "hep-th",
    reportNumber = "IPMU17-0136",
    doi = "10.4310/ICCM.2018.v6.n1.a6",
    journal = "ICCM Not.",
    volume = "06",
    number = "1",
    pages = "46--119",
    year = "2018",
}

@unpublished{Costello:2019tri,
    author = "Costello, Kevin and Yamazaki, Masahito",
    title = "{Gauge Theory And Integrability, III}",
    eprint = "1908.02289",
    archivePrefix = "arXiv",
    primaryClass = "hep-th",
    reportNumber = "IPMU19-0110",
    year = "2019",
}

@unpublished{Gahramanov:2026tln,
    author = "Gahramanov, Ilmar and Pazarci, Ali",
    title = "{Nonlocal integrable equations from string worldsheet symmetries}",
    eprint = "2612.27183",
    archivePrefix = "arXiv",
    primaryClass = "math-ph",
    year = "2026",
}

@article{Delduc:2019whp,
    author = "Delduc, Francois and Lacroix, Sylvain and Magro, Marc and Vicedo, Benoit",
    title = "{A unifying 2D action for integrable $\sigma$-models from 4D Chern-Simons theory}",
    eprint = "1909.13824",
    archivePrefix = "arXiv",
    primaryClass = "hep-th",
    doi = "10.1007/s11005-020-01268-y",
    journal = "Lett. Math. Phys.",
    volume = "110",
    number = "7",
    pages = "1645--1687",
    year = "2020",
}

@article{Fordy:1983ax,
    author = "Fordy, A. P. and Kulish, P. P.",
    title = "{Nonlinear Schr{\"o}dinger equations and simple Lie algebras}",
    doi = "10.1007/BF01214664",
    journal = "Commun. Math. Phys.",
    volume = "89",
    pages = "427--443",
    year = "1983",
}

@article{Satsuma:1982pc,
    author = "Satsuma, J. and Hirota, R.",
    title = "{A coupled KdV equation is one case of the four-reduction of the KP hierarchy}",
    doi = "10.1143/JPSJ.51.3390",
    journal = "J. Phys. Soc. Jap.",
    volume = "51",
    pages = "3390--3397",
    year = "1982",
}

@article{Vicedo:2017cge,
    author = "Vicedo, Benoit",
    title = "{On integrable field theories as dihedral affine Gaudin models}",
    eprint = "1701.04856",
    archivePrefix = "arXiv",
    primaryClass = "hep-th",
    doi = "10.1093/imrn/rny128",
    journal = "Int. Math. Res. Not.",
    volume = "2020",
    number = "15",
    pages = "4513--4601",
    year = "2020",
}

@article{Zakharov:1973pp,
    author = "Zakharov, V. E. and Mikhailov, A. V.",
    title = "{Relativistically invariant two-dimensional models in field theory integrable by the inverse problem technique}",
    journal = "Sov. Phys. JETP",
    volume = "47",
    pages = "1017--1027",
    year = "1978"
}

@article{Berenstein:2002jq,
    author = "Berenstein, David Eliecer and Maldacena, Juan Martin and Nastase, Horatiu Stefan",
    title = "{Strings in flat space and pp waves from $\mathcal N=4$ super Yang-Mills}",
    eprint = "hep-th/0202021",
    archivePrefix = "arXiv",
    doi = "10.1088/1126-6708/2002/04/013",
    journal = "JHEP",
    volume = "04 (2002)",
    pages = "013",
    year = "2002",
}

@article{Zakharov:1979jc,
    author = "Zakharov, V. E. and Takhtajan, L. A.",
    title = "{Equivalence of the nonlinear Schr{\"o}dinger equation and the equation of a Heisenberg ferromagnet}",
    doi = "10.1007/BF01030253",
    journal = "Theor. Math. Phys.",
    volume = "38",
    pages = "17--23",
    year = "1979",
}

@book{Faddeev:1987ph,
    author = "Faddeev, L. D. and Takhtajan, L. A.",
    title = "{Hamiltonian methods in the theory of solitons}",
    publisher = "Springer",
    address = "Berlin",
    year = "1987"
}

@article{Kamchatnov:2002,
  author  = {Kamchatnov, Anatoly M. and Pavlov, Maxim V.},
  title   = {{On generating functions in the AKNS hierarchy}},
  journal = {Phys. Lett. A},
  volume  = {301},
  pages   = {269--274},
  year    = {2002},
  note    = {\arxiv{nlin/0208025}}
}

@article{Vekslerchik:2012,
  author  = {Vekslerchik, Vadim E.},
  title   = {{Functional representation of the negative AKNS hierarchy}},
  journal = {J. Nonlinear Math. Phys.},
  volume  = {19},
  number  = {3},
  pages   = {1250022},
  year    = {2012},
  doi     = {10.1142/S1402925112500222},
}

@article{Aratyn:2000wr,
    author = "Aratyn, H. and Ferreira, L. A. and Gomes, J. F. and Zimerman, A. H.",
    title = "{The Complex sine-Gordon equation as a symmetry flow of the AKNS hierarchy}",
    eprint = "nlin/0007002",
    archivePrefix = "arXiv",
    doi = "10.1088/0305-4470/33/35/101",
    journal = "J. Phys. A",
    volume = "33",
    pages = "L331--339",
    year = "2000",
}

@article{Kruczenski:2004kw,
    author = "Kruczenski, M. and Ryzhov, A. V. and Tseytlin, Arkady A.",
    title = "{Large spin limit of $AdS_5\times S^5$ string theory and low-energy expansion of ferromagnetic spin chains}",
    eprint = "hep-th/0403120",
    archivePrefix = "arXiv",
    reportNumber = "BRX-TH-537",
    doi = "10.1016/j.nuclphysb.2004.05.028",
    journal = "Nucl. Phys. B",
    volume = "692",
    pages = "3--49",
    year = "2004",
}

@unpublished{Krichever:1997sq,
    author = "Krichever, I. M. and Phong, D. H.",
    title = "{Symplectic forms in the theory of solitons}",
    eprint = "hep-th/9708170",
    archivePrefix = "arXiv",
    year = "1997",
}

@article{Hernandez:2004uw,
    author = "Hernandez, Rafael and Lopez, Esperanza",
    title = "{The SU(3) spin chain sigma model and string theory}",
    eprint = "hep-th/0403139",
    archivePrefix = "arXiv",
    reportNumber = "NEIP-04-01, IFT-UAM-CSIC-04-07",
    doi = "10.1088/1126-6708/2004/04/052",
    journal = "JHEP",
    volume = "04 (2004)",
    pages = "052",
    year = "2004",
}

@article{Stefanski:2004cw,
    author = "Stefanski, Jr., B. and Tseytlin, Arkady A.",
    title = "{Large spin limits of AdS/CFT and generalized Landau-Lifshitz equations}",
    eprint = "hep-th/0404133",
    archivePrefix = "arXiv",
    reportNumber = "IMPERIAL-TP-3-04-10",
    doi = "10.1088/1126-6708/2004/05/042",
    journal = "JHEP",
    volume = "05 (2004)",
    pages = "042",
    year = "2004",
}

@unpublished{Gahramanov:2026S5,
  author  = {Gahramanov, Ilmar and Pazarc{\i}, Ali},
  title   = {{Nonlocal vector NLS equations from strings on $\mathbb R_t\times S^5$}},
  year    = {2026},
  note    = {In preparation}
}

@article{Kalousios:2006xy,
    author = "Kalousios, Chrysostomos and Spradlin, Marcus and Volovich, Anastasia",
    title = "{Dressing the giant magnon II}",
    eprint = "hep-th/0611033",
    archivePrefix = "arXiv",
    doi = "10.1088/1126-6708/2007/03/020",
    journal = "JHEP",
    volume = "03 (2007)",
    pages = "020",
    year = "2007",
}

@article{Mikhailov:2015aab,
    author = "Mikhailov, Alexander V. and Papamikos, Georgios and Wang, Jing Ping",
    title = "{Darboux Transformation for the Vector Sine-Gordon Equation and Integrable Equations on a Sphere}",
    eprint = "1507.07248",
    archivePrefix = "arXiv",
    primaryClass = "nlin.SI",
    doi = "10.1007/s11005-016-0855-5",
    journal = "Lett. Math. Phys.",
    volume = "106",
    number = "7",
    pages = "973--996",
    year = "2016",
}

@article{Grigoriev:2007bu,
    author = "Grigoriev, M. and Tseytlin, Arkady A.",
    title = "{Pohlmeyer reduction of $AdS_5\times S^5$ superstring sigma model}",
    eprint = "0711.0155",
    archivePrefix = "arXiv",
    primaryClass = "hep-th",
    reportNumber = "IMPERIAL-TP-AT-2007-4",
    doi = "10.1016/j.nuclphysb.2008.01.006",
    journal = "Nucl. Phys. B",
    volume = "800",
    pages = "450--501",
    year = "2008",
}

@article{Caudrelier:2022jco,
    author = "Caudrelier, Vincent and Stoppato, Matteo and Vicedo, Benoit",
    title = "{Classical Yang-Baxter equation, Lagrangian multiforms and ultralocal integrable hierarchies}",
    eprint = "2201.08286",
    archivePrefix = "arXiv",
    primaryClass = "nlin.SI",
    doi = "10.1007/s00220-023-04871-x",
    journal = "Commun. Math. Phys.",
    volume = "405",
    number = "1",
    pages = "12",
    year = "2024",
}

@article{Fukushima:2021ako,
    author = "Fukushima, Osamu and Sakamoto, Jun-ichi and Yoshida, Kentaroh",
    title = "{Non-Abelian Toda field theories from a 4D Chern-Simons theory}",
    eprint = "2112.11276",
    archivePrefix = "arXiv",
    primaryClass = "hep-th",
    reportNumber = "KUNS-2910",
    doi = "10.1007/JHEP03(2022)158",
    journal = "JHEP",
    volume = "03 (2022)",
    pages = "158",
    year = "2022",
}

@article{Caudrelier:2020bwq,
    author = "Caudrelier, Vincent and Stoppato, Matteo",
    title = "{Multiform description of the AKNS hierarchy and classical r-matrix}",
    eprint = "2010.07163",
    archivePrefix = "arXiv",
    primaryClass = "math-ph",
    doi = "10.1088/1751-8121/abfac9",
    journal = "J. Phys. A",
    volume = "54",
    number = "23",
    pages = "235204",
    year = "2021",
}

@article{Benini:2020skc,
    author = "Benini, Marco and Schenkel, Alexander and Vicedo, Benoit",
    title = "{Homotopical analysis of 4d Chern-Simons theory and integrable field theories}",
    eprint = "2008.01829",
    archivePrefix = "arXiv",
    primaryClass = "hep-th",
    doi = "10.1007/s00220-021-04304-7",
    journal = "Commun. Math. Phys.",
    volume = "389",
    number = "3",
    pages = "1417--1443",
    year = "2022",
}

@unpublished{Ashwinkumar:2026fkz,
    author = "Ashwinkumar, Meer and Yamazaki, Masahito",
    title = "{Renormalization Group Flow from 4d Chern-Simons Theory}",
    eprint = "2611.19517",
    archivePrefix = "arXiv",
    primaryClass = "hep-th",
    reportNumber = "RIKEN-iTHEMS-Report-26",
    year = "2026",
}

@incollection{Calogero:1991,
    author = "Calogero, F.",
    title = "{Why are certain nonlinear PDEs both widely applicable and integrable?}",
    booktitle = "{What Is Integrability?}",
    editor = "Zakharov, V. E.",
    publisher = "Springer",
    address = "Berlin",
    series = "Springer Series in Nonlinear Dynamics",
    pages = "1--62",
    year = "1991",
    doi = "10.1007/978-3-642-88703-1_1",
}

@article{Mikhailov:1981,
  author  = {Mikhailov, A. V.},
  title   = {{The reduction problem and the inverse scattering method}},
  journal = {Physica D},
  volume  = {3},
  pages   = {73--117},
  year    = {1981},
  doi     = {10.1016/0167-2789(81)90120-2}
}

@article{Caudrelier:2018,
  author  = {Caudrelier, Vincent},
  title   = {{Interplay between the inverse scattering method and Fokas's unified transform with an application}},
  journal = {Stud. Appl. Math.},
  volume  = {140},
  pages   = {3--26},
  year    = {2018},
  note    = {\arxiv{1704.05306}}
}

@article{Gurses:2020dsym,
  author  = {G{\"u}rses, Metin and Pekcan, Asl{\i} and Zheltukhin, Kostyantyn},
  title   = {{Discrete symmetries and nonlocal reductions}},
  journal = {Phys. Lett. A},
  volume  = {384},
  pages   = {126065},
  year    = {2020},
  note    = {\arxiv{1906.10871}}
}

@article{Chen:2018sapm,
  author  = {Chen, Kui and Deng, Xiao and Lou, Senyue and Zhang, Da-jun},
  title   = {{Solutions of nonlocal equations reduced from the AKNS hierarchy}},
  journal = {Stud. Appl. Math.},
  volume  = {141},
  pages   = {113--141},
  year    = {2018},
  note    = {\arxiv{1710.10479}}
}

@article{Bittleston:2019gkq,
    author = "Bittleston, Roland and Skinner, David",
    title = "{Gauge Theory and Boundary Integrability}",
    eprint = "1903.03601",
    archivePrefix = "arXiv",
    primaryClass = "hep-th",
    journal = "JHEP",
    volume = "05 (2019)",
    pages = "195",
    year = "2019",
}

@unpublished{Sheng:2026kih,
    author = "Sheng, Dong and Yagi, Junya",
    title = "{Cyclotomic integrable boundaries from four-dimensional Chern-Simons theory}",
    eprint = "2612.23157",
    archivePrefix = "arXiv",
    primaryClass = "hep-th",
    year = "2026",
}

@article{Pazarci:2022zha,
    author = "Pazarci, Ali and Turhan, Umut Can and Ghazanfari, Nader and Gahramanov, Ilmar",
    title = "{Hamiltonian formalism for nonlinear Schr\"odinger equations}",
    eprint = "2205.14721",
    archivePrefix = "arXiv",
    journal = "Commun. Nonlinear Sci. Numer. Simul.",
    volume = "121",
    pages = "107191",
    year = "2023"
}

@unpublished{Pazarci:2026awk,
    author = "Pazarci, Ali and Ghazanfari, Nadir and Gahramanov, Ilmar",
    title = "{Hamiltonian formulation of the supersymmetric KdV equation}",
    eprint = "2605.08065",
    archivePrefix = "arXiv",
    year = "2026"
}

@unpublished{Sabaz:2026vdg,
    author = "Sabaz, Cihan and Gahramanov, Ilmar and Ismailov, Mansur I.",
    title = "{Inverse scattering method for nonlinear negative first order coupled Klein-Gordon equation}",
    eprint = "2609.02844",
    archivePrefix = "arXiv",
    year = "2026"
}

@unpublished{Kaluc:2022vpc,
    author = "Kalu\c{c}, Osman Erkan and Gahramanov, Ilmar",
    title = "{The Gross-Pitaevskii equation from the Heisenberg spin chain}",
    eprint = "2208.06387",
    archivePrefix = "arXiv",
    year = "2022"
}

@article{Vicedo:Gaudin,
  author = {Benoit Vicedo},
  title = {{4D Chern-Simons theory and affine Gaudin models}},
  eprint = {1908.07511},
  archivePrefix = {arXiv},
  journal = {Lett. Math. Phys.},
  volume = {111},
  pages = {24},
  year = {2021},
  doi = {10.1007/s11005-021-01354-9}
}

@article{Lacroix:EM,
  author = {Sylvain Lacroix and Benoit Vicedo},
  title = {{Integrable $\mathcal{E}$-Models, 4d Chern-Simons Theory and Affine Gaudin Models. I. Lagrangian Aspects}},
  eprint = {2011.13809},
  archivePrefix = {arXiv},
  journal = {SIGMA},
  volume = {17},
  pages = {058},
  year = {2021},
  doi = {10.3842/SIGMA.2021.058}
}

@article{Lacroix:Lectures,
  author = {Sylvain Lacroix},
  title = {{4-dimensional Chern-Simons theory and integrable field theories}},
  eprint = {2109.14278},
  archivePrefix = {arXiv},
  journal = {J. Phys. A},
  volume = {55},
  pages = {083001},
  year = {2022},
  doi = {10.1088/1751-8121/ac48ed}
}

@article{CSV:ZM,
  author = {Vincent Caudrelier and Matteo Stoppato and Benoit Vicedo},
  title = {{On the Zakharov-Mikhailov action: $4$d Chern-Simons origin and covariant Poisson algebra of the Lax connection}},
  eprint = {2012.04431},
  archivePrefix = {arXiv},
  journal = {Lett. Math. Phys.},
  volume = {111},
  pages = {82},
  year = {2021},
  doi = {10.1007/s11005-021-01425-x}
}

@unpublished{Terng:Wave,
  author = {Chuu-Lian Terng and Karen Uhlenbeck},
  title = {{1+1 wave maps into symmetric spaces}},
  year = {2003},
  eprint = {math/0311074},
  archivePrefix = {arXiv},
  url = {https://arxiv.org/abs/math/0311074}
}

@article{Dorey:Finite,
  author = {Nick Dorey and Benoit Vicedo},
  title = {{On the Dynamics of Finite-Gap Solutions in Classical String Theory}},
  eprint = {hep-th/0601194},
  archivePrefix = {arXiv},
  journal = {JHEP},
  volume = {07 (2006)},
  pages = {014},
  year = {2006},
  doi = {10.1088/1126-6708/2006/07/014}
}

@article{Dorey:Symp,
  author = {Nick Dorey and Benoit Vicedo},
  title = {{A Symplectic Structure for String Theory on Integrable Backgrounds}},
  eprint = {hep-th/0606287},
  archivePrefix = {arXiv},
  journal = {JHEP},
  volume = {03 (2007)},
  pages = {045},
  year = {2007},
  doi = {10.1088/1126-6708/2007/03/045}
}

@article{Mikhailov:Bi,
  author = {Andrei Mikhailov},
  title = {{Bihamiltonian structure of the classical superstring in $AdS_5 \times S^5$}},
  eprint = {hep-th/0609108},
  archivePrefix = {arXiv},
  journal = {Adv. Theor. Math. Phys.},
  volume = {14},
  pages = {1585--1620},
  year = {2010},
  doi = {10.4310/ATMP.2010.v14.n6.a1}
}

@article{Spradlin:Dress,
  author = {Marcus Spradlin and Anastasia Volovich},
  title = {{Dressing the Giant Magnon}},
  eprint = {hep-th/0607009},
  archivePrefix = {arXiv},
  journal = {JHEP},
  volume = {10 (2006)},
  pages = {012},
  year = {2006},
  doi = {10.1088/1126-6708/2006/10/012}
}

@article{Kalousios:Multi,
  author = {Chrysostomos Kalousios and Georgios Papathanasiou},
  title = {{Giant Magnons in Symmetric Spaces: Explicit $N$-soliton solutions for $CP^n$, $SU(n)$ and $S^n$}},
  eprint = {1005.1066},
  archivePrefix = {arXiv},
  journal = {JHEP},
  volume = {07 (2010)},
  pages = {068},
  year = {2010},
  doi = {10.1007/JHEP07(2010)068}
}

@article{Dodd:HS,
  author = {R. K. Dodd and A. P. Fordy},
  title = {{On the integrability of a system of coupled KdV equations}},
  journal = {Phys. Lett. A},
  volume = {89}, pages = {168--170}, year = {1982},
  doi = {10.1016/0375-9601(82)90199-2}
}

@article{Popowicz:1997qp,
    author = "Popowicz, Ziemowit",
    title = "{Integrable system constructed out of two interacting superconformal fields}",
    eprint = "hep-th/9702090",
    archivePrefix = "arXiv",
    doi = "10.1088/0305-4470/30/22/027",
    journal = "J. Phys. A",
    volume = "30",
    pages = "7935--7944",
    year = "1997"
}

@inproceedings{Prochazka:2024xyd,
    author = "Proch{\'a}zka, Tom{\'a}{\v{s}}",
    title = "{$\mathcal{W}$-Algebras and Integrability}",
    booktitle = "{15th International Workshop on Lie Theory and Its Applications in Physics}",
    eprint = "2402.10016",
    archivePrefix = "arXiv",
    primaryClass = "hep-th",
    doi = "10.1007/978-981-97-6453-2_25",
    pages = "313--339",
    year = "2025"
}

@unpublished{Gahramanov:2026mf,
  author  = {Gahramanov, Ilmar and Pazarc{\i}, Ali},
  title   = {{A Lagrangian multiform for the AKNS hierarchy from four-dimensional Chern-Simons theory}},
  year    = {2026},
  note    = {In preparation}
}

\end{document}